\PassOptionsToPackage{table,xcdraw,dvipsnames}{xcolor}
\documentclass[sigconf,nonacm]{acmart}
\usepackage{tikz,booktabs,xspace,xcolor,graphicx}\usetikzlibrary{arrows.meta,fit,backgrounds,calc,decorations.pathreplacing}

\definecolor{acmblue}{HTML}{1F5FA8}
\definecolor{acmred}{HTML}{B03A2E}
\definecolor{acmgray}{HTML}{4B5563}
\definecolor{boxrule}{HTML}{6B7280}
\definecolor{boxbg}{HTML}{F3F4F6}
\definecolor{uwpurple}{HTML}{4B2E83}
\definecolor{uwgold}{HTML}{B7A57A}
\definecolor{uwgoldtext}{HTML}{85703A}

\newcommand{\iMS}{\textsf{iMS}\xspace}
\newcommand{\code}[1]{\texttt{#1}}
\newcommand{\gcnv}{\phi_{\text{GCN}}}
\newcommand{\sysFCFS}{FCFS (vLLM)}
\newcommand{\sysMLFQ}{Agent-MLFQ (Autellix)}
\newcommand{\sysIMS}{iMS (priority action)}
\newcommand{\takeaway}[1]{\par\smallskip\noindent\fcolorbox{boxrule}{boxbg}{
  \parbox{\dimexpr\linewidth-2\fboxsep-2\fboxrule\relax}{\small #1}}\par\smallskip}

\usepackage{algorithm}\usepackage{algpseudocode}

\begin{document}
\title{iMS Priority: A Resilient Scheduler for Chains of Intelligent Microservices}

\author{Sajad H. Al Hamada}
\affiliation{
  \institution{University of Washington}
  \city{WA}
  \country{USA}}
\email{sajjad09@u.washington.edu}

\author{Arvind Krishnamurthy}
\affiliation{
  \institution{University of Washington}
  \city{WA}
  \country{USA}}
\email{arvind@cs.washington.edu}

\author{Dongfang Zhao}
\affiliation{
  \institution{University of Washington}
  \city{WA}
  \country{USA}}
\email{dzhao@cs.washington.edu}

\begin{abstract}
An LLM agent turns one user request into a chain of dependent model calls: a ReAct loop, a tree search, a multi-turn conversation.
Serving engines still schedule each call as an independent request, and schedulers that look across calls rank an agent only by the service it has already received.
We view the design patterns inside an agent as \emph{Intelligent Microservices}: each is invoked by a prompt, keeps state in the KV cache, and follows a characteristic
computation \emph{rhythm}, the way its remaining work changes as it runs. \iMS\ reads that rhythm from the structure of the running call graph with a meta-trained graph encoder
and orders requests in a multi-level feedback queue whose levels come from the predicted remaining time of the agent's pattern. A bounded TD3 residual, trained with a
slowdown reward that charges an agent for its own waiting and for the delay it inflicts on others, shifts each agent by at most one level.
All learning runs in a control plane beside the engines, off the token-generation path, so inference cannot add latency to decoding.
We implement \iMS\ in vLLM and evaluate it on Qwen3-4B with four GPUs against stock vLLM scheduling and the Autellix multi-level queue on a mixed load of Chat, ReAct and LATS agents. 
We also test serving without declared agent types, a transfer to a larger model, and the headroom left to an oracle that knows every agent's remaining time.
Beyond gains in latency, iMS opens a broader agenda: pattern-level service objectives, elastic placement and scaling of agent workloads, resilience to failures and load spikes, and a 
reusable abstraction layer between agent frameworks and inference infrastructure.
\end{abstract}

\maketitle
\section{Introduction}
\label{sec:intro}

Serving workloads are shifting from independent requests to \emph{agents}:
chains of dependent LLM calls in which each call's output determines the demand
of its successors~\citep{langgraph,gptswarm}. A ReAct loop~\citep{react}, a
Tree-of-Thought expansion, or a language-agent tree search~\citep{lats} is a
stochastic, branching trajectory whose shape is revealed only as it executes.
The engines underneath these agents, vLLM~\citep{vllm}, SGLang~\citep{sglang},
vAttention~\citep{vattention}, optimize individual requests and remain
\emph{agent-unaware}: hence the waiting queue is ordered by arrival, and the KV cache
manager moves blocks only when a request happens to be inspected. Scheduling an
agent while seeing only its next request produces two systems pathologies.
\emph{Head-of-line (HoL) blocking} occurs at two levels: long calls delay short
calls, and agents made of many calls delay agents made of few.
\emph{Cold-memory and churn penalties} occur when the KV state of a paused agent, 
such as due to a tool-call, decays in access frequency while still occupying scarce GPU memory, or when co-resident 
agents evict one another's blocks and force recomputation or
cross engine transfer. Both surface to the user as missed latency objectives
for the agent as a whole rather than for any single request.

Existing approaches fall short in two ways. \textbf{First, they act on a thin
summary of the agent.} Stock engines such as vLLM see arrival time only while Agent-aware schedulers
such as Autellix~\citep{autellix} track cumulative service and wait time per
agent run and use those two numbers to drive a multi level feedback queue, which
reduces HoL blocking. However, two scalars cannot express that a tree expansion is
about to fan out, that a ReAct loop is close to finishing and should be
protected rather than demoted, or that a chat turn will keep returning. The gap
between such statistics driven heuristics and an oracle that knows remaining
service is consistent (\S\ref{sec:oraclegap}); we read it as a gap in
\emph{information}, not in the ordering algorithm. \textbf{Second, their
actuation is static.} Demotion thresholds, agent-to-engine pinning, and
eviction policy are fixed in advance, whereas the best choice depends jointly on
which patterns are running, the current load, and where each agent's KV state
lives. Prefill/decode disaggregation~\citep{distserve} improves how an admitted
batch is executed which is a running-queue policy, but leaves \emph{which} requests to admit, and where, to the
waiting-queue policy. These two limits define what \iMS\ changes: what the scheduler
sees of an agent, and what it can do about it.

\textbf{The \iMS\ framework.} This research presents \iMS, a learned scheduler for
agentic LLM serving built on three ideas.
\emph{(1) The scheduling unit is the design pattern.} The patterns that recur
inside agents behave like microservice chains, with two differences: invocation
is prompt-based, so the call graph is stochastic and revealed only as it
runs, and the dominant transport cost is KV block movement rather than
serialization. We call them \emph{Intelligent Microservices} (\iMS) and make
them the unit at which knowledge accumulates and credit is assigned. It is finer
than the agent, because a long agent is not uniformly long, and coarser than
the request, which is too small to express a trajectory level intent.
\emph{(2) The scheduler learns what kind of computation it is looking at.}
Patterns differ in computation \emph{rhythm}: a ReAct loop is a sequential chain
whose remaining time falls as it progresses, a tree search is a short burst of
parallel calls, a chat is a long run of small turns. A meta trained graph
convolutional network (GCN) over the agent's partial execution DAG maps a
pattern to one of a small set of rhythms. We say small set because patterns that reduces to one
another share a rhythm of computation and hence they share the same management strategy. 
A TD3 policy then turns that rhythm, the attained service, and a summary of engine telemetry into a bounded 
residual on top of a hazard ladder multi level feedback queue
(\S\ref{sec:repr}, \S\ref{sec:policy}). The meta learning lives in the GCN: it
is trained episodically, as a prototypical network, so that no single pattern
distribution dominates the embedding and an unfamiliar agent lands near the
rhythm it resembles.
\emph{(3) Learning runs out of band.} A sharded in memory registry decouples a
lean, modified vLLM~V1 data plane from a control-plane sidecar running on a
100\,ms loop, so the data plane reads action coefficients in $O(1)$ and never
blocks on inference. A hybrid lifecycle covers the cold start: until enough of
an agent's DAG is visible, a deterministic ladder places it by predicted
remaining time; after that the learned residual takes over.

\takeaway{\textbf{Hypothesis.} The more a scheduler knows about an agent's
execution, the more scheduling performance it recovers; cumulative service and
wait time are a lossy summary of what is knowable.}

\textbf{Contributions.}
\begin{itemize}
  \item \textbf{The \iMS\ abstraction} (\S\ref{sec:design}): agentic design
  patterns, seen as chains of intelligent microservices, as first-class
  scheduling entities and as the credit-assignment horizon.
  \item \textbf{A learned rhythm representation} (\S\ref{sec:repr}): a
  meta-trained GCN feeding a compact 17-dimensional state, with the declared
  type optional.
  \item \textbf{A hybrid learned scheduler} (\S\ref{sec:policy}): a hazard
  ladder during discovery, then a TD3 residual that shifts the level, orders
  within a level and scales the quantum, with a pattern-scoped, bounded reward.
  \item \textbf{A decoupled system and an evaluation} (\S\ref{sec:system},
  \S\ref{sec:eval}) over vLLM~V1, including an oracle-gap analysis and the
  engineering it took to serve label-free.
\end{itemize}

\begin{figure}[t]
\centering
\includegraphics[width=\linewidth]{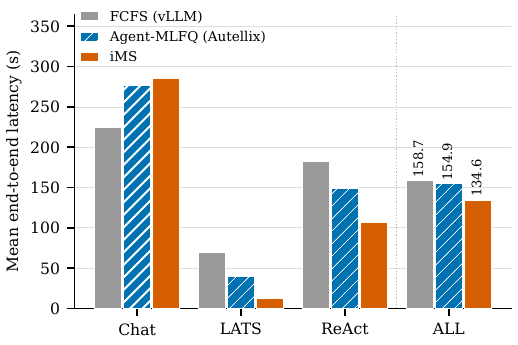}
\caption{Mean end-to-end latency (s) on the 299-run mix (N-300), Qwen3-4B on four
GPUs, by agent type and over all runs (ALL). \iMS\ (declared types) is lowest on ALL,
LATS and ReAct and statistically unchanged against \sysMLFQ\ on Chat
(\S\ref{sec:starve}).}
\label{fig:headline}
\Description{Grouped bar chart of mean end-to-end latency for FCFS, Agent-MLFQ and iMS on Chat, LATS, ReAct and all runs. iMS is lowest on LATS, ReAct and all runs and similar to Agent-MLFQ on Chat.}
\end{figure}

\textbf{Results.} We demonstrate \iMS\ on mixed load of 299 agent runs of
Chat, ReAct and LATS, which we call N-300 and use throughout the paper. The mix is
deliberate: the three rhythms share the same queues, waiting and running, and interfere with one another,
so the load creates the congestion and trade-offs between agents that a
scheduler can exploit. The size of any gain depends on that congestion and interference; when
queues are short there is little to reorder. On Qwen3-4B with four GPUs, \iMS\
lowers mean end-to-end latency to 134.6\,s (Figure~\ref{fig:headline}), 13.1\% below
\sysMLFQ\ (154.9\,s) and 15.2\% below \sysFCFS\ (158.7\,s). This is the operating
point at which we first show \iMS\ how early break free performing better than both baselines where in 
this 299 congestion gain comes from LATS and ReAct, whose short remaining times the
ladder recognizes; Chat is statistically unchanged against \sysMLFQ\ (paired mean
difference $+9.5$\,s, 95\% CI $[-5.9,+25.6]$\,s), and no agent is starved
(\S\ref{sec:starve}). Serving without declared types costs 0.4--2.6\% on ALL and stays
10.8--11.6\% below \sysMLFQ\ (\S\ref{sec:labelfree}). The remaining gap to an
oracle sits in Chat, because a type level prior discards within type shortest first
ordering (\S\ref{sec:disc}). The main results are on Qwen3-4B with four GPUs; a transfer test
to Qwen3-30B-A3B-Instruct-2507-FP8 shows that the policy is partly model-dependent
(\S\ref{sec:model}).

\textbf{Roadmap.} Section~\ref{sec:bg} describes the serving engine and characterizes
agent traffic. Section~\ref{sec:design} presents the \iMS\ abstraction, the lifecycle and
the ladder; \S\ref{sec:repr} and \S\ref{sec:policy} define what the policy sees and how it
acts and is rewarded; \S\ref{sec:system} describes the decoupled system. Section~\ref{sec:eval}
evaluates it, including serving without declared types (\S\ref{sec:labelfree}), and
\S\ref{sec:disc} states what the learned policy does.
describes the planned elastic layer, and \S\ref{sec:related} places the work among related systems.

\section{Background and Characterization}
\label{sec:bg}

This section prepares the ground for the design in \S\ref{sec:design}. We first describe the
parts of a vLLM engine that decide when an agent's calls run (\S\ref{sec:lifecycle}), then
define the terms we use for agents and their execution (\S\ref{sec:defs}), and finally
characterize the traffic that our training harness generates, to show what a scheduler can
and cannot read off cheap statistics (\S\ref{sec:insights}).

\subsection{The Serving Engine The Defualts}
\label{sec:lifecycle}

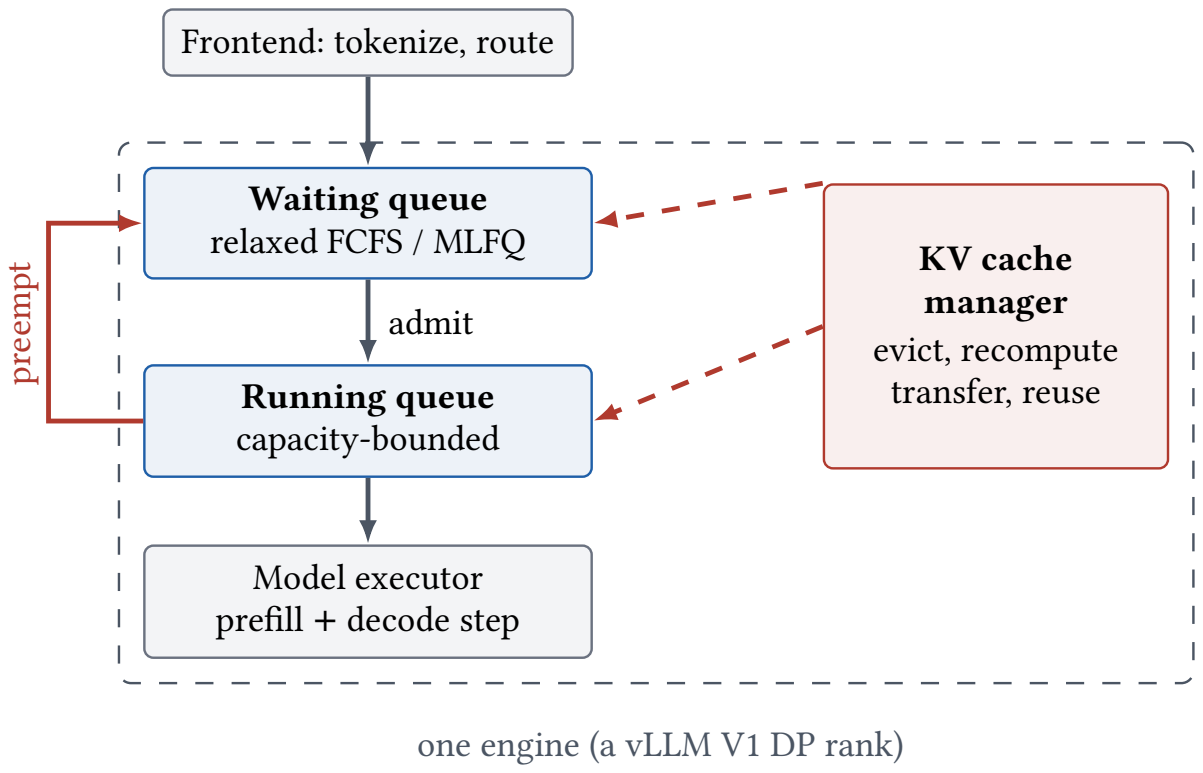
\begin{figure}[t]
\centering
\resizebox{0.95\linewidth}{!}{\begin{tikzpicture}[font=\scriptsize,
  box/.style={draw=boxrule,fill=boxbg,rounded corners=1.5pt,align=center,inner sep=3pt},
  qbox/.style={draw=acmblue,fill=acmblue!8,rounded corners=1.5pt,align=center,inner sep=3pt},
  kbox/.style={draw=acmred,fill=acmred!8,rounded corners=1.5pt,align=center,inner sep=3pt},
  ar/.style={-{Latex[length=4pt]},draw=acmgray,thick}]
\node[box,minimum width=2.1cm] (fe) at (0,3.15) {Frontend: tokenize, route};
\node[qbox,minimum width=2.6cm] (wq) at (0,2.1) {\textbf{Waiting queue}\\relaxed FCFS / MLFQ};
\node[qbox,minimum width=2.6cm] (rq) at (0,0.95) {\textbf{Running queue}\\capacity-bounded};
\node[box,minimum width=2.6cm] (ex) at (0,-0.1) {Model executor\\prefill $+$ decode step};
\node[kbox,minimum width=2.0cm,minimum height=1.65cm] (kv) at (3.65,1.5) {\textbf{KV cache}\\\textbf{manager}\\[1pt]evict, recompute\\transfer, reuse};
\draw[ar] (fe) -- (wq);
\draw[ar] (wq) -- node[right,pos=0.5]{admit} (rq);
\draw[ar] (rq) -- (ex);
\draw[ar,draw=acmred] (rq.west) -- ++(-0.55,0) |- (wq.west);
\node[acmred,rotate=90] at (-2.0,1.52) {preempt};
\draw[ar,dashed,draw=acmred] (kv.west) -- (rq.east);
\draw[ar,dashed,draw=acmred] (kv.north west) -- (wq.east);
\begin{scope}[on background layer]
\node[draw=acmgray,dashed,rounded corners=2pt,fit=(wq)(rq)(ex)(kv),inner sep=4pt] (eng) {};
\end{scope}
\node[font=\scriptsize,acmgray] at (1.7,-0.95) {one engine (a vLLM V1 DP rank)};
\end{tikzpicture}
}
\caption{The default engine. Agent-aware scheduling acts on the
\emph{waiting} queue (which request is admitted next, in what order);
prefill/decode disaggregation acts on the \emph{running} queue. Both must
contend with the KV cache manager (red), which acts only reactively by
default.}
\label{fig:sched}
\Description{Block diagram of one vLLM V1 engine: frontend, waiting queue, running queue, model executor, and the KV cache manager with preemption arrow.}
\end{figure}

Figure~\ref{fig:sched} shows the engine components that matter. vLLM~V1
serves a model with one or more data-parallel (DP) replicas behind a frontend
that tokenizes requests and routes each to the least loaded rank, using
periodic updates of each rank's waiting and running queue occupancy. Because
every replica holds the same model, KV state is \emph{addressable} across
replicas: a block produced on one rank is meaningful on any other, so
cross engine reuse and migration are expressible, although V1 does not itself
ship cross rank migration.

On each forward pass, each \emph{step}, the scheduler sweeps both queues,
running queue first. For each running request it checks whether the request
finished or must be preempted, for example, because there is no space to generate more tokens.
Preempted requests have their blocks freed and return to the waiting queue, where they
are recomputed on resumption, possibly from prefix cache hits;
surviving requests have their block movements arranged by the KV cache manager.
The running queue has a fixed capacity, so the scheduler then checks for
headroom and admits requests from the waiting queue. Three consequences of this
loop drive the rest of the paper.

\noindent\textbf{Prefill and decode are mixed in both queues.} Preemption
returns decode phase requests to the waiting queue, and a preempted request
may not resume as a decode: if its blocks did not survive, it is re admitted as
a prefill. Phase is not a stable property of a request.

\noindent\textbf{Both queues are \emph{relaxed} FCFS by default.} A request whose turn
arrives may still be skipped because its blocks must be moved or recomputed.
Ordering is advisory, not binding, and the same relaxation applies to any
priority queue implementation, which is why priority must be co designed with
block placement rather than set in isolation.

\noindent\textbf{KV movement \emph{is} scheduling.} PagedAttention~\citep{vllm}
reduces block movement by enabling reuse, but movement still persists, driven by
preemption, capacity pressure and cross engine migration, and it is stochastic.
The KV cache manager orchestrates it and, like most of the engine, it is
\emph{reactive}: it acts when a request is inspected in a queue, never before.

Taken together, these three consequences describe the head-of-line problem of
\S\ref{sec:intro} in engine terms: a request waits where it arrived, whatever agent it
belongs to, and the machinery that could move its state is reactive. The next subsection
defines what an agent is to such an engine.

\subsection{Agents as Chains of Intelligent Microservices}
\label{sec:defs}

We use four terms throughout.

\noindent\textbf{Definition 1 (Execution DAG).} The execution DAG of an agent
run has one node per LLM request and an edge from request $u$ to request $v$
when $v$'s prompt depends on $u$'s output. It is revealed only as the agent
executes.

\noindent\textbf{Definition 2 (Pattern instance).} An \iMS\ pattern instance $P$
is a bounded sub computation of an agent, such as one ReAct loop, with a start, a
node set $V_P$, and a terminal event: completion, or abandonment on timeout.

\noindent\textbf{Definition 3 (Lineage).} A lineage is one agent run. It
contains one or more pattern instances; every run in our experiments contains
exactly one.

\noindent\textbf{Definition 4 (Service and wait time).} A request accrues
service time while it executes and wait time while it is queued. Requests in one
super step overlap, so a lineage's service and wait time advance by the maximum
over the concurrent requests, the critical path, not their sum.

The analogy to a classical microservice chain is deliberate, and so are its two
differences: invocation is prompt based, so the DAG is stochastic, and the
dominant transport cost is KV block movement rather than serialization.
Autellix~\citep{autellix} schedules an agent run as a whole from its cumulative
service and wait time; \iMS\ instead reasons about the chain's \emph{rhythm},
the pattern level computation that the next calls are likely to follow. The next
subsection asks whether that rhythm is visible in the traffic, and whether cheaper
statistics can capture it.

\subsection{Insights}
\label{sec:insights}

To see what a scheduler can and cannot read off cheap statistics, we
characterize the agent traffic our training harness generates: 299 agent runs of
Chat, ReAct and LATS from three one GPU Qwen3-4B scenarios. Every quantity below
is a property of the agents' own work (calls, tokens, request overlap), not of
the scheduler that served them.

\begin{table}[t]
\caption{Per agent work by pattern (calls and tokens are median/p90, with the
maximum for calls; peak inflight is the largest number of overlapping requests).}
\label{tab:insight}
\centering
\small
\begin{tabular}{lrccc}
\toprule
Pattern & Agents & Calls & Tokens & In-flight \\
\midrule
Chat  & 99 & 3/14/358 & 2{,}097/11{,}419 & 1/1 \\
ReAct & 99 & 12/18/24 & 41{,}800/62{,}844 & 1/1 \\
LATS  & 101 & 3/3/8 & 735/942 & 3/5 \\
\bottomrule
\end{tabular}

\end{table}

\noindent\textbf{Insight 1: Demand is concentrated in a few agents, far more in
tokens than in calls.} The top 10\% of agents account for 42.4\% of all tokens
(44.8\% of calls), and the top 20\% for 69.6\% (60.4\%). The largest agent uses
121.5$\times$ the median agent's tokens. A few long agents therefore hold the
engine while short ones queue behind them, which is head-of-line blocking at the
agent level. A count of calls hides how unequal this is: the agent at the 90th
percentile makes only 5.0$\times$ the calls of the median agent but moves 24.4$\times$ its
tokens. A scheduler that counts calls sees a mild difference between a typical
agent and a heavy one, when the heavy one moves nearly ten times the tokens.

\noindent\textbf{Insight 2: Patterns differ in shape, not just size.} Chat
agents are sequential chains with small prompts. Chat and LATS make a similar
number of calls (median 3 and 3), yet a Chat agent moves 2.80$\times$ as many
tokens (median 3{,}097 versus 735), and ReAct is only few more calls (median 12) than both 
Chat and LATs yet in average it moves 41{,}800 tokens because each of its calls re-sends a
growing context. LATS agents,in the another hand, issue bursts of parallel requests (median peak of
three in flight, up to five) while Chat and ReAct never overlap. Neither the
number of calls nor elapsed time identifies which agent will be expensive.

\begin{figure}[t]
\centering
\includegraphics[width=\linewidth]{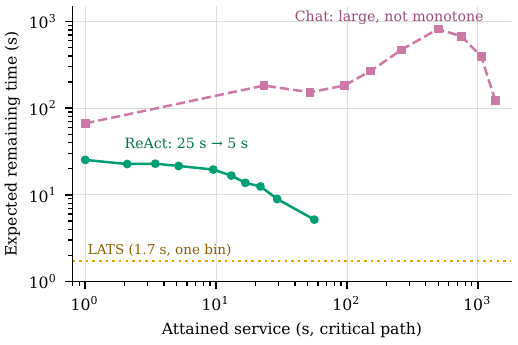}
\caption{Expected remaining time against attained service for the three patterns, from
the mean-residual-life table the ladder reads (fit offline on earlier Qwen3-4B runs, 10 bins of
critical-path seconds; each point is a bin plotted at its lower edge, and Chat's first bin,
which starts at 0, is plotted at 1\,s). ReAct's remaining time falls as it accrues
service, LATS is short at every stage (a single bin), and Chat's is large and not
monotone.}
\label{fig:hazard}
\Description{Log-log line chart of expected remaining time against attained service. The ReAct line falls from about 25 to 5 seconds. The Chat line is between 60 and 820 seconds and rises then falls. The LATS line is flat at about 1.7 seconds.}
\end{figure}

\noindent\textbf{Insight 3: Remaining time falls with attained service for
ReAct, so ranking by attained service is backwards.} For ReAct, expected
remaining time drops as an agent accumulates service (about 25\,s to 5\,s): it
has an \emph{increasing hazard}. Ranking ReAct agents by a table of expected
remaining time given type and attained service gives a within type Spearman
correlation with true remaining time of $+0.49$ held out, whereas ranking by
least attained service gives $-0.51$. Chat is the opposite case: its hazard is
effectively unpredictable ($-0.07$ held out for the table, $+0.35$ for attained
service). Statistics that rank one rhythm correctly rank another one backwards,
which is why \iMS\ conditions the ladder on the rhythm. Figure~\ref{fig:hazard} shows
the shape behind these correlations, in the table the ladder reads; the held-out values
above are computed on agents that were not used to fit that table.

\takeaway{\textbf{What the traffic says.} Demand is concentrated in few agents, so ordering
matters (Insight 1); patterns differ in shape, so no single statistic summarizes them
(Insight 2); and which statistic ranks correctly depends on the pattern (Insight 3).
The design in \S\ref{sec:design} is built on the third point.}

\section{The \iMS\ Framework}
\label{sec:design}

This section builds \iMS\ from the abstraction down to the actuation. We first define
the unit that is scheduled, the pattern instance. We then describe the architecture that
lets a learned policy steer a vLLM engine without running on its token-generation path,
the lifecycle through which an instance moves from a deterministic ladder to a learned
residual, and finally why the waiting queue is a multi-level feedback queue and what that
means for starvation.

\subsection{The \iMS\ Abstraction}

Agents are not monolithic long jobs but compositions of recurring
\emph{design patterns}: ReAct loops, Reflection cycles, Tree-of-Thought
expansions, Debate rounds, each a bounded sub computation with a
characteristic fan out, an internal call graph and a completion condition,
exactly like a classical microservice chain. Two differences matter.
Invocation is \emph{prompt-based}, so the call graph is stochastic and revealed
only as it executes; and the dominant transport cost is \emph{KV-block
movement} rather than payload serialization, charged against a
capacity bounded resource. We call these patterns \emph{Intelligent
Microservices} (\iMS) and make them the scheduling unit. Our premise is that
satisfying end-to-end, agent-level objectives requires satisfying them at the
agent's sub components, so \iMS\ optimizes at that granularity, within and
across agents.

Two consequences are practical. Because the pattern instances of one agent sit
in a single execution DAG, they inherit and influence one another's features
through message passing in the graph encoder, which is how ``long agent''
versus ``short agent'' information reaches the policy. Each agent run in our current experiments is a single pattern
instance, so this cross pattern propagation is a property of the design that will be evaluated on multi-patterns agents. And because the unit is the pattern
rather than the agent, \iMS\ does not pin an agent to one engine: placement is decided
per pattern instance. In our experiments each agent run is a single instance, so each
run stays on the engine it first reached. (The swap branch of \iMS\ that would move it is not part
of the iMS priority-only system. It is part of the iMS autoscaler.) The abstraction fixes the unit scheduling. The
next subsection describes the machinery that does the scheduling of this unit.

\subsection{Architecture}

Figure~\ref{fig:arch} shows the decomposition. \iMS\ is organized around a
shared \emph{registry}, a key-value store built on the TCPStore primitive of
PyTorch Distributed~\citep{pytorch} one server, hosted by the API-server process. It serves less as
storage than as a communication channel between a lean vLLM data plane and an asynchronous
control-plane sidecar, out of band of the GPU execution path. Keys are partitioned by writer and by
pattern instance, and almost every key has exactly one writer, an engine, the control plane, or the
load balancer, so no locking is required; the few keys that are genuinely shared (a pattern instance's
routing entry and a lineage's index) use compare-and-set with retry. The data plane writes
telemetry, throttled to at most one write per key per 100\,ms, and serves action coefficients from a
local cache that one batched read refreshes at most every 100\,ms; the control plane aggregates state,
runs inference and writes coefficients back on a 100\,ms loop. Between refreshes the data plane's
lookups are $O(1)$ reads of local memory, and no inference ever runs on the token-generation path:
the engine uses the last published coefficients until new ones arrive. The policy manages each
vLLM engine separately: nothing in its state, action or reward depends on the number of engines, so
the same policy applies unchanged to more engines. The shared control plane, in contrast, scales with
the number of active pattern instances. We are planning an optimized version of the shared control-plane 
that makes the design fully engine-count independent.

The architecture is what keeps learning off the engine's critical path. The next subsection
describes what the learned part decides, and when.

\subsection{Hybrid Orchestration Lifecycle}

\begin{figure*}[t]
\centering
\resizebox{0.95\linewidth}{!}{\begin{tikzpicture}[font=\scriptsize,
  st/.style={draw=boxrule,fill=boxbg,rounded corners=1.5pt,align=center,inner sep=3pt,minimum width=2.7cm},
  p1/.style={draw=acmgray,fill=white,rounded corners=1.5pt,align=center,inner sep=3pt,minimum width=3.2cm},
  p2/.style={draw=acmred,fill=acmred!7,rounded corners=1.5pt,align=center,inner sep=3pt,minimum width=2.9cm},
  ar/.style={-{Latex[length=4pt]},draw=acmgray,thick}]
\node[font=\scriptsize\bfseries] at (0,2.3) {Example agent: SWE-Agent};
\node[st] (s0) at (0,1.65) {1. Initialization};
\node[st] (s1) at (0,0.95) {2. Codebase analysis};
\node[st] (s2) at (0,0.25) {3. Code editing};
\node[st] (s3) at (0,-0.45) {4. Unit-test sandbox};
\node[st] (s4) at (0,-1.15) {5. Review and merge};
\draw[ar] (s0)--(s1); \draw[ar] (s1)--(s2); \draw[ar] (s2)--(s3); \draw[ar] (s3)--(s4);
\node[p1,minimum height=1.75cm] (d1) at (3.9,1.4) {\textbf{Phase 1: Discovery}\\[2pt]hazard-ladder MLFQ\\level from predicted\\remaining time\\partial DAG in registry};
\node[font=\scriptsize,acmgray] at (3.9,0.3) {fewer than 3 nodes};
\node[p2,minimum height=1.5cm] (pA) at (7.75,1.9) {\textbf{\iMS\ pattern A}\\sequential,\\growing context};
\node[p2,minimum height=1.5cm] (pB) at (10.85,1.9) {\textbf{\iMS\ pattern B}\\parallel / tree\\fan-out};
\node[p2,minimum height=1.5cm] (pC) at (13.95,1.9) {\textbf{\iMS\ pattern C}\\short chat\\turns};
\node[draw=acmred,fill=acmred!10,rounded corners=1.5pt,align=center,inner sep=3pt,minimum width=9.1cm] (gw) at (10.85,0.4) {\textbf{Learned residual $\pi$}\\$\gcnv$: rhythm\quad engine reading\quad hazard belief: remaining time};
\node[draw=acmred,fill=white,rounded corners=1.5pt,align=center,inner sep=3pt,minimum width=9.1cm] (act) at (10.85,-0.95) {\textbf{Engine actuation}\\ladder shift $\{-1,0,+1\}$\quad order within level\quad quantum $\times(0.5+\pi)$};
\draw[ar,draw=acmred] (d1.east) -- ++(0.4,0) |- (pA.west);
\draw[ar,draw=acmred] (pA.south) -- (pA.south|-gw.north);
\draw[ar,draw=acmred] (pB.south) -- (pB.south|-gw.north);
\draw[ar,draw=acmred] (pC.south) -- (pC.south|-gw.north);
\draw[ar,draw=acmred] (gw) -- (act);
\draw[decorate,decoration={brace,amplitude=3pt,mirror},draw=acmgray] (6.3,-1.95) -- (15.4,-1.95) node[midway,below,font=\scriptsize,yshift=-2pt] {reward fires once per completed \iMS\ pattern, not once per request};
\end{tikzpicture}
}
\caption{The hybrid lifecycle: the hazard ladder alone (Phase~1) gives way to a
learned residual (Phase~2) as an agent's structure is revealed. Actions are
emitted every control tick; credit is assigned per completed pattern.}
\label{fig:lifecycle}
\Description{Lifecycle diagram: an example agent's stages, Phase 1 discovery, three pattern instances under a learned residual, and engine actuation.}
\end{figure*}
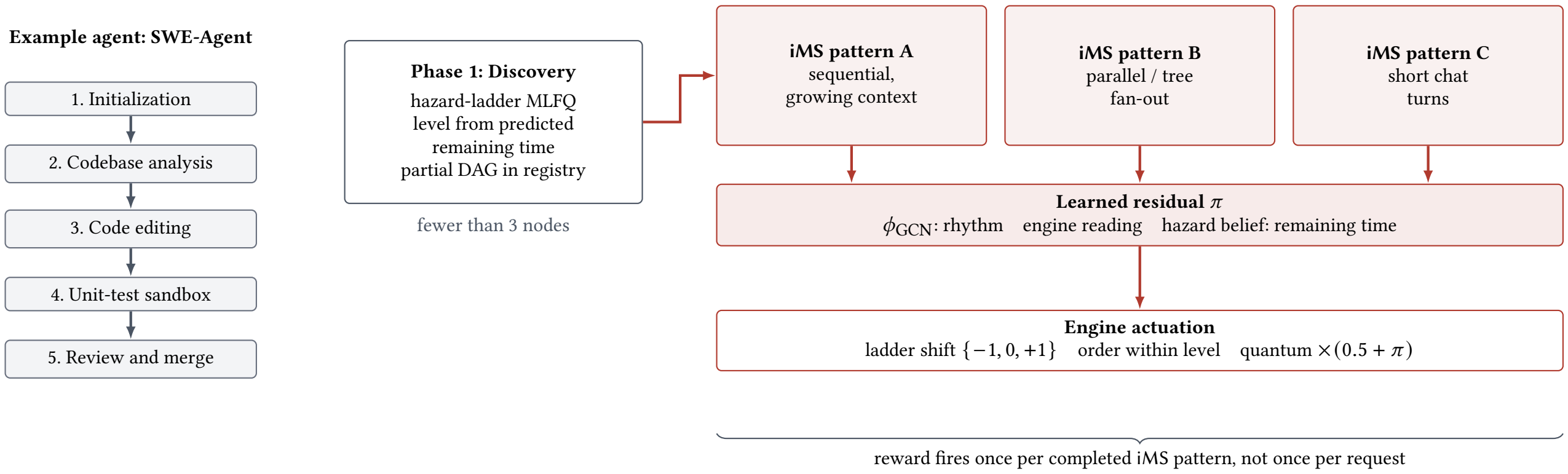

Agentic workloads are non clairvoyant: at arrival, a request that begins a
ten step ReAct trajectory is indistinguishable from a single turn chat. \iMS\
therefore runs a hybrid loop (Figure~\ref{fig:lifecycle}): a deterministic ladder
places an instance while little is known about it, and a learned residual adjusts that
placement once its structure is visible. In both phases the
waiting queue is a four-level multi-level feedback queue whose level is set from
the \emph{predicted remaining time} of the instance.

\noindent\textbf{Predicted remaining time.} A table of mean residual life,
indexed by pattern type and attained service. Ten bins of critical path
seconds is fit offline from logged runs. An instance with type $t$ and
attained service $a$ has predicted remaining time $\hat r = \mathrm{MRL}[t,a]$.
The level is the position of $\hat r$ against the thresholds 10, 50 and 200\,s
(levels $L_0$ to $L_3$), the values used with Qwen3-4B; \S\ref{sec:model}
rescales them for the 30B model. For an increasing hazard pattern
such as ReAct, $\hat r$ falls as service accrues, so the ladder promotes the
agent as it nears completion. This is the opposite of attained service ranking
(\S\ref{sec:insights}).

\noindent\textbf{Phase 1: discovery.} While an instance has fewer than three
nodes, the level placemnt comes from the ladder. The first request of a pattern
goes to the least loaded engine and later requests stay on that engine.
Meanwhile the data plane records each step's footprint and builds the partial
DAG in the registry.

\noindent\textbf{Phase 2: learned residual.} Once an instance has accumulated
three nodes, the TD3 policy takes control of it. It outputs a priority coefficient
$\pi\in[0.25,0.75]$. The instance's level is its ladder level plus a bounded
shift,
\begin{equation}
\mathrm{shift}(\pi)=\Big\lfloor (0.5-\pi)\,2K+\tfrac12\Big\rfloor,\quad K=2,
\label{eq:shift}
\end{equation}
which takes values in $\{-1,0,+1\}$ ($+1$ demotes one level, $-1$ promotes). The
same $\pi$ also sets the order inside a level (heap key $-\pi$) and scales the
instance's quantum by $0.5+\pi$. The policy is therefore a \emph{residual}: the
ladder carries the prior, and the policy adjusts it where the structure of the
instance says the prior is wrong. Moreover, using the same $\pi$ for all three 
actions re-leveling, re-ordering within a level, and adjusting quantum is deliberate.
It encourages the TD3 policy to implicitly formulate the problem as a linear program, finding the $\pi$ that minimizes the combined cost of these actions.
This approach helps avoid offering premiums at a single tick.

Algorithm~\ref{alg:sched} gives the scheduler. Routing is sticky: a pattern instance's first
request goes to the least used engine (waiting$\times4$ + running), and later requests follow its routing
entry, which keeps its KV cache where it was built. Algorithm~\ref{alg:lb} gives this rule and
the swap rule, which the priority-only system does not use. It is built for the autoscaler.
Section~\ref{sec:repr} defines what the policy sees at Phase~2, and \S\ref{sec:policy} how it is
rewarded.
\begin{algorithm}[t]
\caption{The \iMS\ scheduler, per engine ($\theta=(10,50,200)$\,s, $K=2$, levels $L_0\dots L_3$). Phase~1: ladder only. Phase~2: the policy's coefficient $\pi$ shifts the level, orders the request within it and scales its quantum. $Q(\ell)$ is a jittered quantum (centre 2.5\,s in evaluation). Anti-starvation promotion is off in every reported result.}
\label{alg:sched}
\small
\begin{algorithmic}[1]
\Function{Resolve}{instance $P$}\Comment{level, quantum, key}
  \State $a\gets$ committed service of $P$
  \State $\hat r\gets \mathrm{MRL}[\text{type}(P),a]$ \Comment{label-free: $B[\cdot]$}
  \State $\ell_0\gets$ first $\ell$ with $\hat r\le\theta_\ell$, else $L_3$
  \If{$P$ has fewer than three nodes} \Return $(\ell_0,\,Q(\ell_0),\,\bot)$ \EndIf
  \State $\pi\gets$ policy coefficient in $[0.25,0.75]$
  \State $s\gets\lfloor(0.5-\pi)\,2K+\tfrac12\rfloor\in\{-1,0,+1\}$ \Comment{$+$ demotes}
  \State $\ell\gets\mathrm{clip}(\ell_0+s,0,3)$
  \State \Return $(\ell,\;Q(\ell)\,(0.5+\pi),\;\pi)$
\EndFunction
\Procedure{OnArrival}{request $r$ of $P$}
  \State $(\ell,q,\pi)\gets$ \Call{Resolve}{$P$};\; push $r$ to level $\ell$ with quantum $q$ and heap key $-\pi$
\EndProcedure
\Procedure{Schedule}{}\Comment{each engine step}
  \State run the head of the lowest non-empty level
  \For{each waiting request $r$ of $P$}\Comment{re-level}
    \State $(\ell,q,\pi)\gets$ \Call{Resolve}{$P$};\; \textbf{if} $\ell\ne r.\text{level}$ \textbf{then} move $r$ to level $\ell$
  \EndFor
\EndProcedure
\Procedure{OnQuantumExpiry}{running $r$}
  \If{waiting head's level $\le\min(r.\text{level}+1,3)$}
    \State demote $r$ one level and requeue it \Comment{KV freed}
  \Else\State renew $r$'s quantum in place
  \EndIf
\EndProcedure
\end{algorithmic}
\end{algorithm}

\begin{algorithm}[t]
\caption{Routing in the \iMS\ load balancer (frontend). The swap rule is active only when the lock and swap actions are enabled, which is not the case in the priority-only system.}
\label{alg:lb}
\small
\begin{algorithmic}[1]
\Procedure{Route}{request $r$}
  \If{$r$ names a data-parallel rank} \Return it \EndIf
  \State $\rho\gets$ routing entry of $r$'s pattern instance
  \If{$\rho$ exists and names a valid engine $e$ (its swap target if set, else its current engine)} \Return $e$ \Comment{sticky} \EndIf
  \State \Return the engine minimizing $4\cdot\text{waiting}+\text{running}$ \Comment{first request: least used}
\EndProcedure
\Procedure{Swap}{instance $P$, output $h$}\Comment{control plane, lock/swap enabled}
  \If{$|h|<\theta_h$ \textbf{or} 3\,s cooldown \textbf{or} 10 swaps issued} \Return \EndIf
  \State $d\gets$ engine holding most of $P$'s lineage blocks \textbf{if} $h<0$ \textbf{else} the least used engine
  \State \textbf{if} $d\ne P.\text{engine}$ \textbf{then} record $d$ as $P$'s swap target
\EndProcedure
\end{algorithmic}
\end{algorithm}

\subsection{Why MLFQ, and Why It Has No Promotion Sweep}
\label{sec:antistarve}

\iMS\ keeps a multi-level feedback queue as the waiting queue implementation,
not as the scheduling policy but as an \emph{actuation surface}: it gives the
policy two independent axes, ordering within a level and placement across
levels, where a single priority queue collapses them into one and plain FCFS
offers neither.

A heuristic MLFQ must guard against starvation, because a level that depends only on
attained service can only get worse. Autellix promotes a call to its top queue when its
program's ratio of total waiting time to total service time exceeds a threshold
$\beta$~\citep{autellix}. \iMS\ has no such sweep, and the reasons are specific.
First, the ladder level is a function of \emph{predicted remaining time}, which
falls as an increasing hazard agent progresses, so a ReAct agent moves \emph{up}
as it nears completion without any timer. Second, the residual can promote an
instance by one level, and cumulative wait time is a state feature, so the
policy can see that an instance has waited; the latency term of the reward
(\S\ref{sec:policy}) grows with the wait, so waiting is priced. Both are
learned behaviours bounded by one level, and there is no
worst case bound on waiting.

The cost shows up where the table is uninformative. Chat's predicted remaining
time never drops below the level 2 threshold, so a Chat agent sits at $L_2$ or
$L_3$ however long it waits, and the residual's one level promotion is the 
relief. Its end-to-end tail is unchanged against \sysMLFQ\ (set by the length
of the longest agents). \sysMLFQ\ runs Autellix's own promotion rule. For \iMS\ we also implemented and tested an
optional anti-starvation rule, the same ratio test, which moves a waiting request to level~0 once the ratio
of its wait to its service exceeds $\beta$ (Phase~1 only); $\beta=1.5$ and $3$ showed
no gain at 197 agent runs, and the rule is off ($\beta=0$) in every \iMS\ result we report. In replay an aging rule returns Chat's time only at the exchange
rate of what ReAct loses (\S\ref{sec:disc}). Whether Chat is starved in real serving is therefore
an empirical question, which \S\ref{sec:starve} answers on the same 299 agent runs.

In short, the abstraction names what is scheduled, the registry keeps learning off the
engine's critical path, the lifecycle pairs a deterministic prior with a bounded learned
correction, and the feedback queue is the surface on which both act. What remains is the
policy's input and how it learns: \S\ref{sec:repr} and \S\ref{sec:policy}.

\begin{figure*}[t]
\centering
\resizebox{0.95\linewidth}{!}{\begin{tikzpicture}[font=\scriptsize,
  box/.style={draw=boxrule,fill=boxbg,rounded corners=1.5pt,align=center,inner sep=3.5pt},
  dp/.style={draw=acmblue,fill=acmblue!8,rounded corners=1.5pt,align=center,inner sep=3.5pt},
  cp/.style={draw=acmred,fill=acmred!7,rounded corners=1.5pt,align=center,inner sep=3.5pt},
  reg/.style={draw=acmgray,fill=white,rounded corners=1.5pt,align=center,inner sep=3.5pt},
  ar/.style={-{Latex[length=4pt]},thick}]
\node[box,minimum width=2.4cm,minimum height=1.5cm] (ag) at (0,1.5) {\textbf{Annotated}\\\textbf{agents}\\[1.5pt]A1: \iMS\{ToT, \dots\}\\A2: \iMS\{\dots, ReAct\}};
\node[dp,minimum width=3.4cm] (api) at (3.6,2.7) {vLLM API server\\tokenize $\cdot$ central router};
\node[dp,minimum width=3.4cm,minimum height=1.45cm] (dps) at (3.6,0.9) {\textbf{DP ranks (V1)}\\[2pt]scheduler: hazard-ladder MLFQ\\KV manager\\executor: prefill $+$ decode};
\node[reg,minimum width=2.6cm,minimum height=1.9cm] (reg) at (9.4,1.7) {\textbf{Sharded registry}\\\textbf{(TCPStore)}\\[2pt]agents, pattern ids\\telemetry, DAGs\\action coefficients $\pi$\\$O(1)$ non-blocking};
\node[cp,minimum width=4.2cm] (enc) at (14.6,2.85) {\textbf{Encoders}\\[1.5pt]$\gcnv$: partial DAG $\rightarrow$ rhythm $p$ (3)\\engine reading: telemetry window mean (6)};
\node[cp,minimum width=4.2cm] (rl) at (14.6,1.4) {\textbf{TD3 policy}\\[1.5pt]actor, twin critics, delayed update\\17-d state $\rightarrow\pi\in[0.25,0.75]$};
\node[cp,minimum width=4.2cm] (rw) at (14.6,0.15) {\textbf{Pattern-scoped reward}\\fires at pattern completion};
\begin{scope}[on background layer]
\node[draw=acmblue,dashed,rounded corners=2pt,fit=(api)(dps),inner sep=6pt] (dpb) {};
\node[draw=acmred,dashed,rounded corners=2pt,fit=(enc)(rl)(rw),inner sep=6pt] (cpb) {};
\end{scope}
\node[font=\scriptsize\bfseries,acmblue] at (3.6,-0.85) {DATA PLANE (GPU critical path)};
\node[font=\scriptsize\bfseries,acmred] at (14.6,-0.85) {CONTROL PLANE (out-of-band, 100\,ms loop)};
\draw[ar,draw=acmgray] (ag.east) -- (dpb.west|-ag);
\draw[ar,draw=acmred,dashed] ($(dpb.east)+(0,0.55)$) -- node[above]{telemetry} ($(reg.west)+(0,0.55)$);
\draw[ar,draw=acmred,dashed] ($(reg.east)+(0,0.55)$) -- node[above]{state} ($(cpb.west)+(0,0.55)$);
\draw[ar,draw=acmblue] ($(cpb.west)+(0,-0.55)$) -- node[below]{actions} ($(reg.east)+(0,-0.55)$);
\draw[ar,draw=acmblue] ($(reg.west)+(0,-0.55)$) -- node[below]{$O(1)$ read} ($(dpb.east)+(0,-0.55)$);
\end{tikzpicture}
}
\caption{The decoupled \iMS\ architecture. A TCPStore registry is the communication channel
between a lean vLLM data plane and an asynchronous control plane sidecar. The data plane reads
coefficients from a local cache in $O(1)$ and proceeds, so control-plane inference cost never lands
on the token-generation critical path.}
\label{fig:arch}
\Description{Architecture diagram: annotated agents enter the vLLM data plane; a registry connects it to the control plane holding encoders, a TD3 policy and the reward.}
\end{figure*}
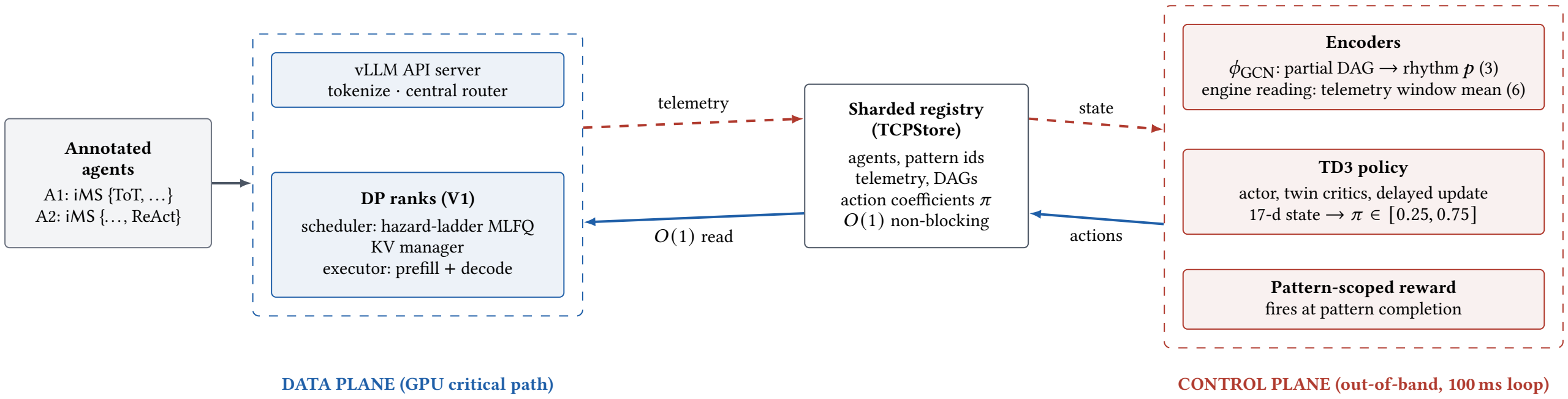

\section{Representing the Environment}
\label{sec:repr}

\S\ref{sec:design} described what the policy decides and when. This section describes what it
sees. We first give the compact state that the policy consumes, then the two components that fill most
of it: the rhythm encoder, a graph network meta-trained to map a partial execution graph to a computation
rhythm, and the engine reading, a short summary of recent telemetry. Both are kept deliberately small, for
the reasons given where each is introduced.

\subsection{What the Policy Sees}

\begin{figure}[t]
\centering
\resizebox{\linewidth}{!}{\begin{tikzpicture}[font=\scriptsize,
  inb/.style={draw=boxrule,fill=boxbg,rounded corners=1.5pt,align=left,inner sep=3pt,minimum width=3.0cm},
  enc/.style={draw=acmred,fill=acmred!8,rounded corners=1.5pt,align=center,inner sep=3pt,minimum width=2.2cm},
  ar/.style={-{Latex[length=4pt]},draw=acmgray,thick}]
\node[font=\scriptsize\bfseries] at (0,3.45) {Inputs};
\node[font=\scriptsize\bfseries] at (4.0,3.45) {Blocks of the state};
\node[font=\scriptsize\bfseries] at (7.6,3.45) {Actor input};
\node[inb] (i1) at (0,2.7) {partial DAG: nodes $=$ requests,\\edges $=$ block overlap};
\node[inb] (i2) at (0,1.65) {attained service, declared or\\predicted type (label-free: head)};
\node[inb] (i3) at (0,0.6) {queue wait, rank on the engine};
\node[inb] (i4) at (0,-0.45) {telemetry window: arrival, queue,\\preempt, KV util., frag., service};
\node[enc] (e1) at (4.0,2.7) {rhythm $p$ \quad (3)};
\node[enc] (e2) at (4.0,1.65) {hazard block \quad (3)};
\node[enc] (e3) at (4.0,0.6) {wait, rank, AET \quad (3)};
\node[enc] (e4) at (4.0,-0.45) {engine reading \quad (6)};
\node[enc] (e5) at (4.0,-1.5) {prior belief \quad (2)};
\node[draw=acmblue,fill=acmblue!8,rounded corners=1.5pt,align=center,inner sep=3pt,minimum height=3.8cm,minimum width=1.3cm] (fu) at (7.6,0.9) {$s$\\[2pt]17-d\\[2pt]$\to\pi$};
\draw[ar] (i1)--(e1); \draw[ar] (i2)--(e2); \draw[ar] (i3)--(e3); \draw[ar] (i4)--(e4);
\foreach \e in {e1,e2,e3,e4,e5} \draw[ar] (\e.east) -- (fu.west|-\e);
\node[font=\scriptsize,acmgray,align=center] at (0,-1.5) {SVM margin: not in the state\\(planned: swap choice)};
\end{tikzpicture}
}
\caption{Composition of the 17-dimensional policy state: structure (rhythm
probabilities), attained service and the hazard belief, queueing context, the
engine reading, and the prior's own belief.}
\label{fig:state}
\Description{Diagram of the state: inputs on the left map to five blocks that feed a 17-dimensional actor input.}
\end{figure}
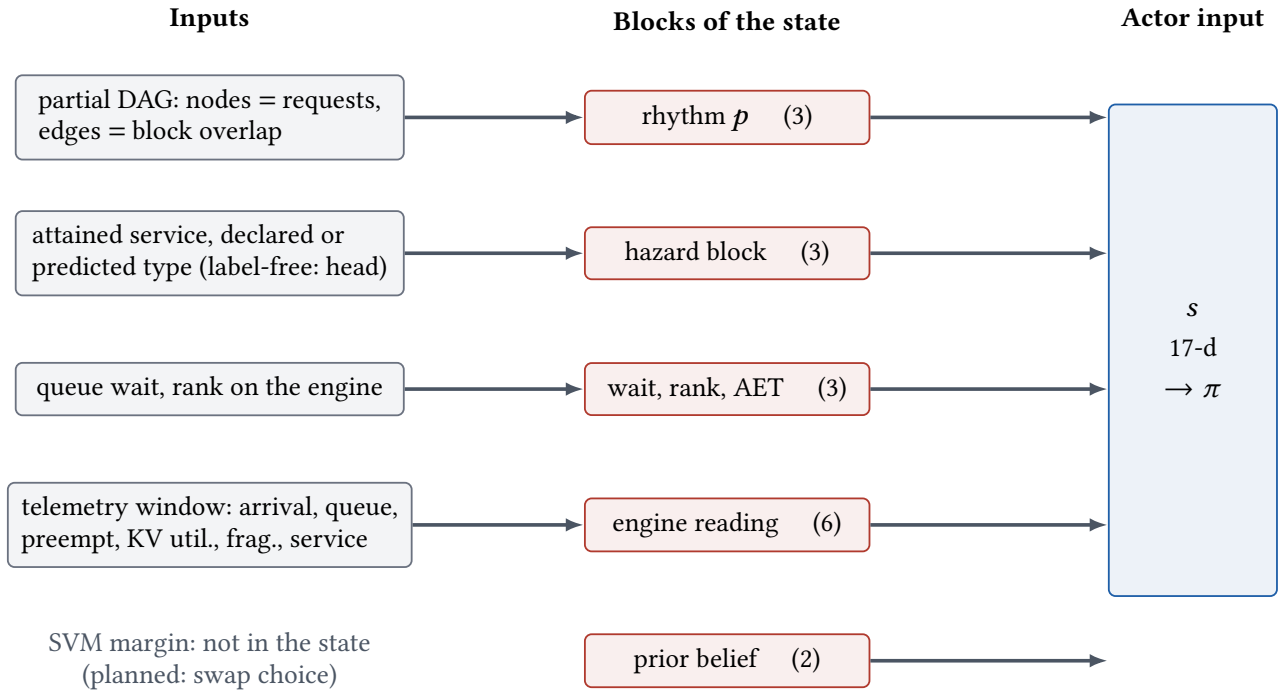

The deployed policy consumes a compact 17-dimensional state
(Figure~\ref{fig:state}) built from four sources: the agent's structure, its
attained service, the engine's recent telemetry, and the table based prior.
\begin{equation}
s=\big[\,p\;(3)\,\|\,\hat h\;(3)\,\|\,w,\ \mathrm{rank},\ \mathrm{AET}\;(3)\,\|\,e\;(6)\,\|\,\hat h'\;(2)\,\big]\in\mathbb{R}^{17}.
\label{eq:state}
\end{equation}
Here $p$ is the probability of each of three computation rhythms; $\hat h$ is the
three-component hazard block (log predicted remaining time, log attained
service, ladder level of the prediction); $w$ is queue wait; $\mathrm{rank}$ is
the instance's rank of predicted remaining time among instances on its engine;
$\mathrm{AET}$ is the accumulated blocking externality of
\S\ref{sec:policy}; $e$ is the windowed mean of the six telemetry channels
(arrival, queue, preemption, KV utilization, KV fragmentation, service rate,
each log or ratio scaled); and $\hat h'$ are two inputs carrying the prior's own
belief.

The earlier design fused a 64-d GCN embedding, a 32-d GRU embedding and an SVM
margin into a 97-d state. The deployed state is compacted on purpose: the GCN
reaches the actor through its rhythm probabilities, a probe of the GRU found a
direct summary of the telemetry window to be better, and the SVM margin is not in
the state yet. The SVM's role is the swap decision and is discussed under planned work.

Two blocks of the state are produced outside the policy: the rhythm probabilities $p$, by the encoder
described next, and the engine reading $e$, described after it.

\subsection{Rhythm Encoder: a Meta-Trained GCN}

\noindent\textbf{Graph.} Each node of the partial execution DAG is one LLM
request, with features manufactured from the data plane:
\[
x_i = [\,L^{\text{in}}_i,\; L^{\text{out}}_i,\; s^{\text{cum}}_i,\;
w^{\text{cum}}_i,\; b_i,\; \rho_i,\; \tau_i,\; u_{\text{LLP}}\,],
\]
namely prompt and generated token counts; cumulative service and wait time, a block count (in the deployed configuration, the prompt-block
count $\mathrm{round}(L^{\text{in}}/16)$ for every node, not live residency;
\S\ref{sec:labelfree}); the parent block-sharing ratio; the step index; and a
global scalar $u_{\text{LLP}}$ that is a constant placeholder (0.5) in every run
reported here. Edges are \emph{affinity} edges weighted by the physical
Block Sharing Ratio,
\begin{equation}
A_{ij} \;=\; \frac{|\mathcal{B}_i \cap \mathcal{B}_j|}
                  {|\mathcal{B}_i \cup \mathcal{B}_j|},
\label{eq:bsr}
\end{equation}
the Jaccard overlap of the two requests' physical block sets. Rather than
labelling nodes with brittle high level semantics, raw physical footprints \emph{are} the structural semantics, so the
learned topology is grounded in memory behaviour rather than prompt text.

\noindent\textbf{Encoder.} Two graph convolution layers~\citep{gcn}
($8\!\to\!64\!\to\!64$, ReLU between) run over the symmetrically normalized,
Jaccard-weighted adjacency, and the node embeddings are mean pooled over the
\emph{active frontier}, the requests currently in flight, to give
$\gcnv\in\mathbb{R}^{64}$. A GCN aggregates over every neighbour under fixed,
externally supplied edge weights, which matches the engine: every node is one
request, and at a scheduling step every queued request is an admissible
candidate. Attention based variants would instead \emph{learn} edge weights we
already know from Equation~\ref{eq:bsr}, at the cost of parameters and latency
inside a 100\,ms budget. A parameter-free $\log(1{+}x)$ layer scales the token, time, block-count and step columns. Without it the
trained encoder reached 0.735 five-way, five-shot accuracy on held-out synthetic episodes, below the 0.799 of a
no-learning baseline on standardized, propagated raw features; with it, 0.902.

\noindent\textbf{Meta-training.} GNNs produce deep, high capacity
representations that adhere closely to their training sample space, while
agents that share surface features frequently differ in behaviour. A plainly
trained encoder is also dominated by whichever pattern distribution is most
frequent in its data. We therefore train the encoder \emph{episodically}, as a
prototypical network~\citep{protonet}: each episode samples five pattern
families, draws five support and ten query partial DAGs per family, forms a
prototype per family as the mean support embedding, and classifies each query
by negative squared Euclidean distance to the prototypes. The cross entropy of
that classification is the only loss, optimized with Adam over 2000 episodes.
Every family contributes equally to every episode, so no one distribution
dominates, and structurally similar patterns land close together. The families
are Chat, ReAct, Parallel, ToT, Debate and Reflection, drawn from per family
partial DAG generators, and the encoder is frozen at serving time. On held-out episodes of the same
generators (six-way test) per-family accuracy is 1.00 for Chat, 0.88 for ReAct, 0.73 for Parallel, 0.90 for
ToT, 0.98 for Debate and 0.94 for Reflection; the main confusion is Parallel with ToT.

\begin{figure*}[t]
\centering
\includegraphics[width=\textwidth]{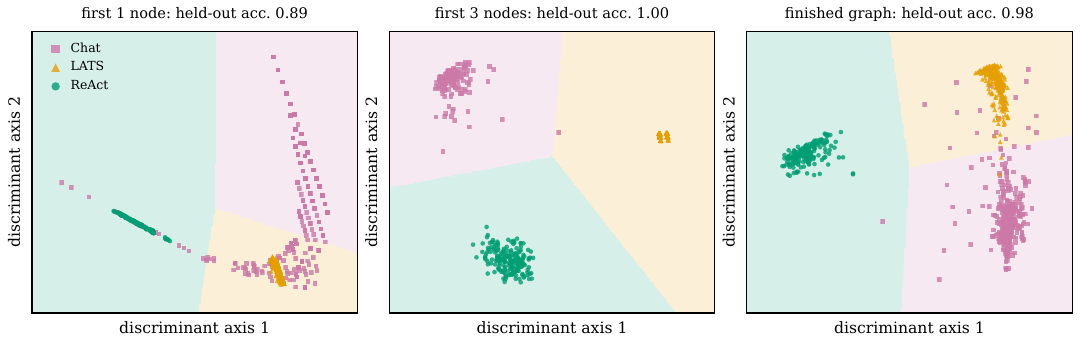}
\caption{Separability of the three deployed rhythms in the graph embedding $\phi$,
projected on the two linear discriminant axes (fit on 70\% of the real agent
graphs, plotted on the held-out 30\%; the split is by graph, so graphs from the
same task can fall on both sides). Shading is the decision rule. Left to right:
only the first node of the graph is visible, the first three nodes, and the
finished graph; the held-out balanced accuracy is in each title (0.89, 1.00,
0.98). With one node, ReAct lies on a line because its graphs differ mainly in
prompt length, and Chat overlaps LATS; LATS graphs all have three nodes, so
its cluster is tight. The test is on held-out graphs of these three types, not
on unseen patterns.}
\label{fig:separability}
\end{figure*}

Figure~\ref{fig:separability} shows why this works: projected onto two linear
discriminant axes, the three rhythms already form separate regions after the
first node and are almost fully separated after three. The accuracies in the
figure (linear discriminant, held-out balanced accuracy) come from a different
protocol than the prototype probe above, so the two sets of numbers are not
meant to match; the figure shows the geometry, the probe measures what the
policy can use.

\noindent\textbf{Rhythms rather than names.} The encoder's job is to map a
pattern to a \emph{computation rhythm}, not to a name of the pattern. Patterns that are
reducible to each other (a tree search whose branches run in parallel resembles
the parallel family) can be managed the same way, so many patterns need
not map to many distributions. In this paper we deliberately selected three
distinct rhythms to experiment with: sequential chains with a growing context
(ReAct), short bursts of parallel calls (LATS), and long runs of small turns
(Chat). LATS is a tree pattern; its resemblance to the parallel family is what
lets \iMS\ steer it.
The generators are synthetic, so we probe the frozen encoder on real graphs from our training runs
(3{,}110 final graphs: Chat 1{,}021, LATS 1{,}395, ReAct 694), with the output length, service and wait of the
active frontier zeroed as at serving time. A five-shot prototype classifier on the embedding separates the three real
types with 0.88 balanced accuracy on the first node, 0.92 on the first two or three, and 0.90 on the finished graph
(chance 0.33). The same pooling on the raw features scores 0.89, 0.82, 0.84 and 0.94, so the encoder helps at two and three
nodes and does not at one node or on finished graphs. Chat is the weak type early (recall 0.64 at one node, 0.76 at two and
three), and LATS graphs in these runs always have three nodes. We therefore do not retrain the encoder on real traces and
fit the heads below on them. The probe does not test unseen patterns: no leave-one-family-out evaluation exists, and the
separation at one node rests largely on prompt-length templates of each type.

\noindent\textbf{From embedding to rhythm.} A linear head on the standardized
embedding gives the probabilities $p$ in the declared-type configuration. In
the label-free configuration a small MLP head with 32 hidden units reads the
embedding together with 15 structural summary statistics of the graph (SC) and outputs the distribution over the three
rhythms; a learned curve $B$ maps (rhythm, attained service) to a predicted
remaining service. SC has three groups. Seven describe the current call and the history so far: log input length of the current node, two further node features, the mean log input and log output length over earlier calls, the mean of one node feature over earlier calls, and a has-history flag. Four describe growth: the signed-log growth of the prompt over its parent, the prompt-to-parent ratio, the mean signed-log growth over earlier calls, and a has-growth flag. Four describe structure: depth, sibling count, number of leaves, and the number of calls so far. The head's belief is used by the ladder only when its
confidence is at least 0.8 and it was issued for the current start time;
otherwise the ladder falls back to attained service. Both heads are fit offline on logged training graphs
(cross-validated by graph); only the encoder is meta-trained.

\subsection{Engine Reading}

The engine block is the mean over a sliding window of 20 telemetry ticks (2\,s at
the 100\,ms control interval) of six channels: arrival rate, queue depth,
preemption rate, KV utilization, KV fragmentation and aggregate service rate,
each log or ratio scaled. The earlier design encoded the window with a
GRU~\citep{gru} (32 hidden units, pretrained on synthetic traces of four load
shapes), whose hidden state captures how load has been moving. A probe comparing
the GRU embedding with the direct summary favored the direct summary, so the
deployed policy reads the windowed means and the GRU is not used at serving time. The scales are the 99th
percentiles of Qwen3-4B telemetry and are reused unchanged for the 30B model (\S\ref{sec:model}).

\noindent\textbf{Summary.} The policy therefore sees by design: three rhythm probabilities from a frozen encoder, a hazard belief
from the table, queueing context, a windowed engine reading and the prior's own belief, 17 numbers in all. What
it does with them, and how it is trained, is the subject of \S\ref{sec:policy}.

\section{Policy, Action, and Reward}
\label{sec:policy}

The previous section turned an agent run into a state vector; this section
says what the policy does with that vector and what it is rewarded for. We
first fix the action and the learner (\S\ref{sec:policy-action}), then define the
reward that credits each decision (\S\ref{sec:policy-reward}), and close by
showing how the two timescales involved fit together.

\subsection{Division of Labour}

The design rests on a clean split: the \emph{state} perceives the environment
and surfaces contention in the underlying agent execution, while the
\emph{reward} declares which contention is undesirable. Keeping them separate
lets the representation be trained once, on system dynamics, while the
objective stays free to change with deployment policy. The rest of the section
is the objective half of that split; the state half was \S\ref{sec:repr}.

\subsection{Action Space and Why TD3}
\label{sec:policy-action}

Every control tick the policy emits, for each active pattern instance in
Phase~2, the priority coefficient $\pi\in[0.25,0.75]$. Through
Equation~\ref{eq:shift} it shifts the instance's ladder level by at most one,
orders the instance within a level and scales its quantum by $0.5+\pi$; this is
the \emph{priority action}, and it is the action being evaluated in this stage.
The earlier design also emitted a cache lock probability $\ell$ and a placement
affinity $h$ (a \emph{hot swap}: move the agent to its blocks rather than the
blocks to the agent). Both are implemented and they are the
subject of the planned autoscaler.

The action is continuous, which rules out value based RL and points to
actor--critic. The critic is required rather than optional: an action's
consequence is a latency outcome many steps later in an intractably large
space, so the actor cannot be trained on observed returns alone. We use
TD3~\citep{td3}: twin critics, delayed policy updates and target smoothing. We
train with discount $\gamma=0$, a contextual bandit view in which each tick's
action is credited with the instance's pattern level reward, because with a
positive discount the learned value became state independent in our earlier
experiments. The bound on $\pi$ is what keeps the policy a residual: it cannot
override the ladder by more than one level.

Training uses the standard TD3 settings: actor and critics with two hidden
layers of 256 units, learning rate $3\times10^{-4}$, target rate
$\tau=0.005$, target-policy noise 0.2 clipped at 0.5, and an actor update every
second critic update. The learner does not see $R_P$ directly. Each instance reward is standardised
by a running mean and variance kept per pattern type, clipped at four standard
deviations, and Chat's weight is doubled afterwards; the logged reward is the
unstandardised $R_P$. Standardising puts the critic's targets on one scale
across the three types.Because the discount is zero, the critic is in effect a regressor from
(state, action) to this reward, and the actor climbs its gradient inside the
bounded action range. With the action fixed and the learner chosen, what remains is the
signal the critic regresses onto.

\subsection{The Reward Engine}
\label{sec:policy-reward}

The reward has to price something a priority change can actually move. Total
wait is nearly conserved when requests are reordered, so promoting one agent
helps only to the extent that the agents it delays are \emph{longer} than it is:
the gain is roughly $\Delta w\,(1/S_i-1/S_{\text{victims}})$ for a wait
$\Delta w$ moved onto victims of service $S_{\text{victims}}$. The reward is
built so that it is charged in exactly that unit, wait relative to service, for
the instance itself and for the agents it delays.

A pattern instance $P$ (one \iMS) has node set $V_P$. Reward fires once, when
$P$ terminates, either completing or being abandoned on timeout, and is credited
to every decision taken while $P$ was under policy control. The deployed reward
is a \emph{slowdown} reward with one term for what the instance suffers and one
for what it inflicts on others:
\begin{equation}
R_P = \Phi\,\mathbb{I}_{\text{complete}}
  - \Big[\,w_{\text{own}}\,\mathrm{Own}_P + w_{\text{ext}}\,\mathrm{Ext}_P
         + w_{\text{waste}}\,\mathrm{Waste}_P + \mathrm{Swap}_P\Big],
\label{eq:reward}
\end{equation}
with $\Phi=10$, $w_{\text{own}}=1$, $w_{\text{ext}}=\tfrac12$ and
$w_{\text{waste}}=0$ in the priority-only reward of the reported checkpoint.
$\mathrm{Swap}_P=0.2$ per hot swap, capped at $5$, so it is zero unless the swap
action is enabled. The reward is finally clipped to $[-50,50]$ as a backstop. Each term is manufactured from data-plane telemetry the same
way the state features are. The floor is $S_{\text{floor}}=1$\,s, the caps $c_{\text{own}}$ and $c_{\text{ext}}$ are both 30, and $\bar S$ starts at 33.4\,s and is an exponential moving average with rate 0.02.

\noindent\textbf{Goal bonus $\Phi$.} Because $\mathbb{I}_{\text{complete}}$ is
zero on an abandoned pattern while the penalties are still charged, work
invested in a pattern that never finishes is pure loss, so the policy cannot
raise its return by starving long reasoning agents for short-term throughput.

\noindent\textbf{Own slowdown $\mathrm{Own}_P$.} The queueing delay the instance
has accrued, relative to the service it has committed,
\[
\mathrm{Own}_P=\min\!\Big(\frac{W_P}{\max(S_P,\,S_{\text{floor}})},\;c_{\text{own}}\Big),
\]
where $W_P$ is its committed wait and $S_P$ its committed service time. A short
agent that waits as long as it runs pays the same as a long agent that does, so
the term prices an instance's own starvation in relative, not absolute, terms.

\noindent\textbf{Externality $\mathrm{Ext}_P$ (head-of-line blocking).}
At each scheduler step $t$, for every co-resident trajectory $j$ that has
already received service, the wait $\Delta w_j(t)$ it accrued in that step,
normalized by the service $s_j(t)$ it has committed so far, is charged to every
other active pattern instance:

\begin{equation}
\begin{split}
\mathrm{AET}_P &= \sum_{t\in\mathcal{W}_P}\;\sum_{j\in\mathcal{N}_t(P),\,s_j(t)>0}
  \min\!\Big(\frac{\Delta w_j(t)}{s_j(t)},\,\kappa\Big),\\
\mathrm{Ext}_P &= \min\!\Big(\frac{\mathrm{AET}_P}{\max(\bar S,\,S_{\text{floor}})},\;c_{\text{ext}}\Big),
\end{split}
\end{equation}
where $\mathcal{W}_P$ is $P$'s residency window, $\mathcal{N}_t(P)$ the
trajectories co-resident with $P$ at step $t$, $\kappa=100$ a per-step cap, and
$\bar S$ a running mean of the service time of completed instances, updated
\emph{after} use so an instance is never compared with itself. Normalizing by the
neighbour's own service makes delaying a short agent cost more than delaying a
long one by the same absolute amount; summing rather than averaging makes the
penalty scale with the number of victims; and dividing by $\bar S$ puts the
externality on the same slowdown scale as $\mathrm{Own}_P$. In the state the
accumulated $\mathrm{AET}$ enters on a logarithmic scale because a hard cap
saturated at high load.

\noindent\textbf{Waste $\mathrm{Waste}_P$ (cold memory and churn).}
The fraction of $P$'s block demand not served from resident state,
\begin{equation}
\mathrm{Waste}_P = \frac{B^{\text{recomp}}_P + \lambda\,B^{\text{transfer}}_P}
   {B^{\text{hit}}_P + B^{\text{recomp}}_P + \lambda\,B^{\text{transfer}}_P},
\end{equation}
with $\lambda=2$. It prices the KV actions (lock, swap). Its weight is zero in
the priority-only reward (a preemption recomputes only about a dozen tokens;
\S\ref{sec:eval}). It is defined here because the planned swap and lock actions reuse it.

\noindent\textbf{An earlier reward.} We first trained with an exponential
latency penalty on the normalized agent latency
$\mathrm{NAL}_P=T^{\text{e2e}}_P\big/\big(\sum_{i\in V_P}(L^{\text{in}}_i+L^{\text{out}}_i)/\hat\theta\big)$
against a per-type budget, plus a capped, log-scaled $\mathrm{AET}$. It required
a per-type SLO and token-rate constants that we could only estimate, so we
replaced it with the slowdown form above, whose two terms are relative and need
no external constants beyond $\bar S$. We report only the slowdown reward.

\subsection{Summary: Two Timescales, One Agent-Level Signal}

Three choices define the policy side of \iMS. The action is one bounded
coefficient, so the learned part can only nudge the ladder, never replace it.
The learner is a twin-critic TD3 with zero discount, so each decision is judged
by the outcome of the agent run it belonged to rather than by a value estimate
that drifts. And the reward is a slowdown, relative wait of the agent itself
plus relative wait it inflicts on others, so a completed run is worth a fixed
bonus and every second of avoidable delay is priced by how short the delayed
agent is. These choices also fix the timescales. Coefficients are recomputed on
the 100\,ms control loop and \emph{applied} on every forward pass, while credit
is assigned once per terminated \iMS. That mismatch is what turns a
request-based engine into an agent-trajectory-aware one without changing the
request lifecycle. The next section describes the system that carries these
coefficients from the control plane to the scheduler within the step budget.

\section{Serving Without Declared Types}
\label{sec:labelfree}

Every result so far told \iMS\ what kind of agent it was serving. That is a convenient assumption, but for a deployment, we want to extend to where an
agent framework does not announce its rhythm. The representation of \S\ref{sec:repr} was built so that it would not have to: the graph encoder and its type head read the rhythm
from the structure of the running call graph. This section removes the declared type from serving and measures it. We state the configuration, give the result,
then describe the three serving-side problems we had to fix to get there.

\subsection{What Changes}

The main results read the agent's declared pattern type to look up its remaining-time table. In the label-free configuration the type is
predicted at serving time. The type head of \S\ref{sec:repr} reads the live
graph and outputs a distribution over \{Chat, LATS, ReAct\}. Its argmax drives
(i) the ladder, where an instance is placed by the table's predicted remaining
time for the typed rhythm, including the Phase~2 base level; (ii) the actor's
state, including the two prior inputs; and (iii) the rank feature. The declared
type is not read by the ladder; the remaining reads (the rank feature for
instances that have no graph yet) are at most 200 of about 259k control ticks.
The policy checkpoint is the same as in the main results and is not retrained
for label-free serving. Every instance enters at $L_0$ before its typed belief
exists, so the first demotion after the typed belief arrives is the price of
serving without labels.

\subsection{Results}

\begin{table}[t]
\caption{Declared type versus label-free serving, mean end-to-end latency (s),
299 agent runs. $\dagger$: the second declared-type run was made while another
user's job was using the GPUs (host load 14.0 against 8.3--8.8; makespan
4910\,s against 4455\,s).}
\label{tab:labelfree}
\centering\small
\resizebox{\columnwidth}{!}{
\begin{tabular}{lrrrr}
\toprule
 & Chat & LATS & ReAct & ALL \\
\midrule
\sysFCFS & 224.1 & 69.8 & 182.7 & 158.7 \\
\sysMLFQ & 277.1 & 39.3 & 149.4 & 154.9 \\
iMS, declared type (2 runs) & 285.0/291.7$^\dagger$ & 13.1/12.1$^\dagger$ & 107.4/106.7$^\dagger$ & 134.6/136.3$^\dagger$ \\
iMS, label-free (2 runs) & 285.3/281.6 & 13.1/12.6 & 117.4/117.7 & 138.1/136.9 \\
\bottomrule
\end{tabular}}
\end{table}

Label-free \iMS\ keeps almost all of the gain (Table~\ref{tab:labelfree}). It reduces ALL by 10.8--11.6\% against
\sysMLFQ\ and 13.0--13.7\% against \sysFCFS, and it is within 0.4--2.6\% of the
declared-type system, about the replicate spread of that system itself
(134.6 against 136.3\,s). It recovers 83--89\% of the declared-type system's gain over \sysMLFQ\ on ALL. LATS matches the declared-type system. Chat is 1.4--3.0\% above
\sysMLFQ, as it is under the declared type (\S\ref{sec:starve}). ReAct is about 10\% slower than the declared-type system (117.6 against
107.1\,s, means of two runs each) and still 21\% faster than \sysMLFQ. The type head is therefore good enough to replace the label,
and the cost of doing so is a ReAct gap that we describe below.

\subsection{What It Took}

\begin{figure}[t]
\centering
\includegraphics[width=\columnwidth]{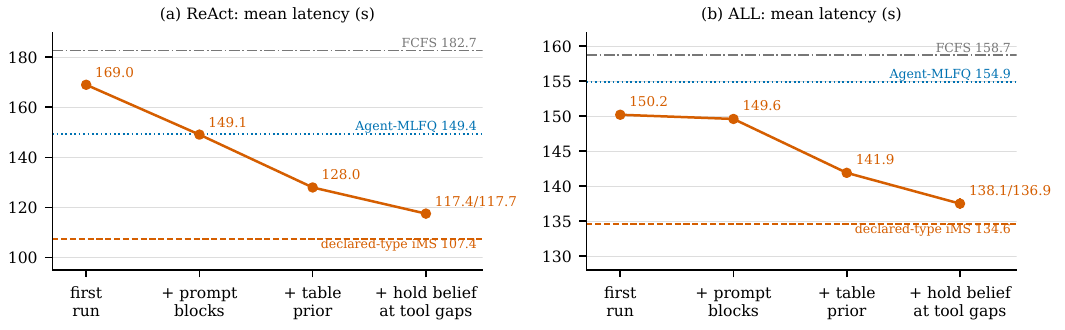}
\caption{Label-free \iMS\ after each serving-side fix (N-300, Qwen3-4B, four GPUs; same checkpoint throughout). The last point is the two replicate runs. The second point was measured
while another user's job was using two of the GPUs, and the third counts 298 of 299 agent runs (a known failed agent).}
\label{fig:labelfree}
\end{figure}

The head was accurate offline (ReAct recall 1.00 at one to three nodes), yet the first label-free run lost most of the gain (ReAct
169.0\,s against 107.4\,s for the declared-type system, Figure~\ref{fig:labelfree}). Three serving-side
mismatches explain the loss, and each was fixed without touching the policy: the checkpoint is unchanged and no part of the learned scheduler was retrained.
\begin{enumerate}
\item \emph{Residency leak.} The head read the KV residency of finished nodes. A
demoted agent loses residency while it waits, the head then read it as Chat, and
the actor demoted it further, a loop from typing to scheduling to residency and back to typing.
Feeding the node's prompt block count instead of
live residency removes the loop (ReAct 169.0 $\to$ 149.1\,s).
\item \emph{Duplicated prior.} The actor's two prior inputs were built from the
same learned curve as the rest of its state, so the table-versus-learned
disagreement it was trained on was always zero. Building them from the table at
the typed rhythm, and placing the ladder by the same table, restores it (ReAct
149.1 $\to$ 128.0\,s).
\item \emph{Belief at the tool gap.} Between two calls of a ReAct agent no node
is in flight, and the head's readout there types ReAct as Chat in 52--70\% of
graphs (0\% in flight). The ladder reads the belief at exactly that instant.
Holding the last in-flight belief through gaps leaves the actor's state untouched
and moves ReAct to 117.4 and 117.7\,s in two runs.
\end{enumerate}

All three are properties of how the head's input is produced and read at serving time, not of the learned policy,
which is why they could be removed without retraining. They are also the cost of the approach: label-free serving needs these three changes over the
declared-type system.

\noindent\textbf{Summary.} Removing the declared type costs about 2\% on ALL and
keeps 83--89\% of the gain over \sysMLFQ, so the rhythm read from the graph is
a usable substitute for a label. The next section steps back from these measurements to what they imply for agent-aware serving.

\section{System Realization}
\label{sec:system}

The earlier sections defined what \iMS\ computes. This section is about where that computation
runs and what it costs. A learned scheduler is only useful if it adds nothing the token-generation path has to wait for, so we
first describe the split between the engine and the control plane
(\S\ref{sec:sys-planes}), then the two cost problems that split had to solve and how
(\S\ref{sec:sys-eng}), and finally the harness that trains the policy
(\S\ref{sec:sys-curriculum}).

\subsection{Data and Control Plane}
\label{sec:sys-planes}

We modify the vLLM~V1 scheduler's \code{\_schedule()} loop. At each step the
data plane performs $O(1)$ non-blocking lookups to enact the out-of-band
parameters; the lookups are served from a local cache of the registry that a single batched
read refreshes at most every 100\,ms. \emph{Priority actuation:} it reads $\pi$ to place
the instance's requests in the ladder, order them within a level and scale
their quanta. The control plane runs outside the engine processes, as a sidecar
thread of the API server. On every 100\,ms tick it reads the registry, encodes
the state of each active pattern instance, queries the actor and publishes the
new coefficients. When a pattern terminates it computes $R_P$, credits the
instance's decisions in a replay buffer, and performs a TD3 update once the
buffer holds a batch. The GCN and TD3 layers therefore never run on the
token-generation path, so inference jitter cannot reach it. The same loop serves
training and evaluation: in evaluation the policy is frozen (no gradient
updates) and exploration noise is zero.

This separation removes inference from the critical path, but it does not make the two
planes free. The scheduler still pays for bookkeeping at every step, and the control loop
still has to finish its work in the time between ticks. The next subsection is about those two costs.

\subsection{Engineering That Made It Fast Enough}
\label{sec:sys-eng}

Two costs threatened the design: the scheduler's per-step cost in the engine, and the control
loop's per-tick cost outside it.

\noindent\textbf{Challenge 1: the step cost in the engine.} Our first scheduler
broadcast each running pattern's accumulated externality (AET) to every waiting
one, an $O(\text{waiting}\times\text{hosted})$ operation that wrote one compressed
record to the registry per pair per step. At saturation a step took 90--98\,ms, of which
\code{schedule()} was 59--78\,ms, with 1{,}100--1{,}370 registry operations per step,
against 19\,ms for \sysFCFS. The cost was in the scheduler, not in the work: token counts were identical
across systems, but in an earlier load test generation throughput per busy engine was 77 tokens/s for Agent-MLFQ against
124 for \sysFCFS. \emph{The fix} was to make the broadcast lazy: each patern
keeps an accumulator that is brought up to date from a running service counter only when read, and
the registry is flushed every 100\,ms rather than every step. Per-request action reads were also
cached with a 100\,ms lifetime. After the change a saturated step took 33--34\,ms
with \code{schedule()} at 8--10\,ms and 75--92 registry operations per step, and a lightly loaded step
20.7\,ms against 19.4\,ms for \sysFCFS.

\noindent\textbf{Challenge 2: the control-loop cost.} The original loop encoded
one instance at a time and cost about 10.3\,ms per instance, so with a hundred
active instances a 100\,ms tick was out of reach. \emph{The fix} was to batch it: one padded
GCN pass, one actor forward, and batched registry reads and writes, with results checked equal
to the per-instance path to about $10^{-6}$. This cut the cost to 0.6\,ms per instance at 92
active instances. The remaining cost was not inference but data: in an earlier
training run at saturation, before the final configuration, a tick took 847--1{,}104\,ms,
about 63\,ms of it reading and building graphs against about 10\,ms for GCN and
actor inference. In the final configuration the loop keeps its schedule: the gap
between ticks was 0.100\,s at the median and 0.114\,s at the 90th percentile and 0.175\,s at the 99th
on four GPUs.

\noindent\textbf{What this leaves.} The engine never waits for the control loop, so a slow tick
cannot slow a token. It can only make the policy's view stale: coefficients are held until the
next publication, and the ladder (\S\ref{sec:design}) keeps ordering requests by the last
$\pi$ in the meantime, which the bounded action range keeps safe. We therefore treat the control
loop's period as a staleness budget and report it, rather than a correctness requirement.

\subsection{Curriculum Training Harness}
\label{sec:sys-curriculum}

A learned scheduler must see contended regimes that production traffic reaches
slowly, so training is driven by a workload generator that spends a fixed time
budget in three stages: 20\% on steady single-pattern traffic; 40\% on
deliberately contended mixes under steady and ramping arrivals; and 40\% on full
coverage of single-pattern and mixed workloads. Task sampling and arrival timing
draw from independent seeded streams so runs are reproducible. The skewed mix
plays the role fault injection plays in prior learned resource
managers~\citep{firm}: it creates the head-of-line situations that matter on
demand, rather than waiting for them to occur.

\noindent\textbf{Summary.} The system keeps learning off the token path by
construction, and the two costs that remained were measured and removed: the engine's step cost by
making the AET broadcast lazy, and the control loop's per-instance cost by batching.
What is left is a staleness budget, not a stall. With the mechanism and its cost
settled, the next section evaluates what it buys.

\begin{figure*}[t]
\centering
\includegraphics[width=\textwidth]{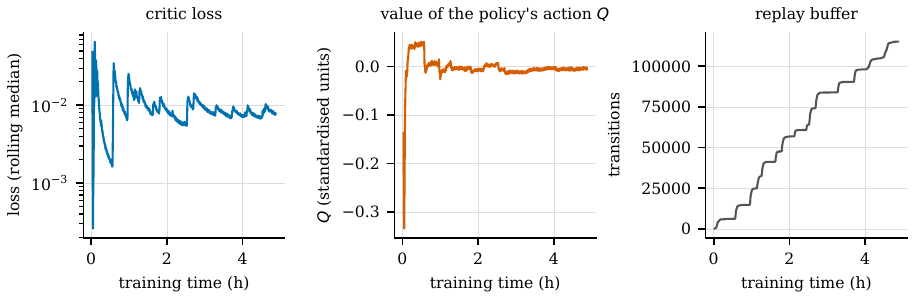}
\caption{Training dynamics of the \iMS\ policy (seed~29, Qwen3-4B, about 4.9\,h).
Left: critic loss (rolling median, log scale; the first 300 updates, on a
near-empty buffer, are omitted). Middle: the critic's value of the policy's own
action, $Q(s,\pi(s))$, in standardised-reward units. Right: replay buffer size.
The loss decays after each step in the buffer, where a new scenario's
transitions arrive. With a zero discount the critic regresses onto the
standardised instance reward, so $Q$ is centred near zero by construction;
these curves show that learning is stable, not how well the policy performs.}
\label{fig:learning-curves}
\end{figure*}

Figure~\ref{fig:learning-curves} shows that training is stable: the critic loss settles within the first hour, and
the replay buffer grows in steps as each curriculum scenario adds its
transitions. The loss jumps when new scenario data enters the buffer and then
decays again, as expected when the load mix changes. Performance is judged by
the end-to-end evaluation in the evaluation section (\S\ref{sec:eval}), not by these curves.

\section{Evaluation}
\label{sec:eval}

The evaluation asks five questions, in the following order.
Does \iMS\ lower latency against both baselines, and where does the gain come from
(\S\ref{sec:headline})? What does it cost, and is any agent starved
(\S\ref{sec:starve})? How much headroom is left to an oracle that knows every agent's
remaining time (\S\ref{sec:oraclegap})? Does \iMS\ survive a wrong remaining-time table
(\S\ref{sec:d2})? And does it carry over when the agent type is not declared
(\S\ref{sec:eval-lf}) or the LLM model changes (\S\ref{sec:model})? We first fix the setup.

\subsection{Setup}

\noindent\textbf{Platform and protocol.} We run vLLM~V1 with the \iMS\ scheduler
serving Qwen3-4B-Instruct-2507~\citep{qwen3} on four NVIDIA A100-SXM4-80GB GPUs of one eight-GPU VM, one engine per GPU (vLLM 0.11.1rc2.dev165, PyTorch 2.8.0). Each arm runs alone on its four GPUs so that arms differ only in the scheduler. The VM is shared:
other users' jobs may occupy the remaining GPUs and share the host CPUs, which we estimate inflates latencies by about 10\%, so we compare arms only within one model and platform; the foreign GPU load is logged for every arm. The evaluated
policy is the same frozen checkpoint (seed~29) in every \iMS\ arm, with
exploration noise off. The evaluation quantum is 2.5\,s, jittered by a factor in
$[0.75,1.5]$. The main results use Qwen3-4B-Instruct-2507; \S\ref{sec:model} reports a transfer test to
Qwen3-30B-A3B-Instruct-2507-FP8, and Qwen3-32B-AWQ is planned.

\noindent\textbf{Workloads.} Three agent simulators generate the traffic: Chat, multi-turn conversations from ShareGPT, 
ReAct, BFCL~v3 multi-turn function calling~\citep{bfcl} against a mock tool API, and LATS, language agent tree
search~\citep{lats} on HotpotQA~\citep{hotpotqa}. Every arm serves the same mixed load of 299 completed agent runs (N-300): about 100 of each type, with sampling and
arrival timing drawn from the same seeds that creats the congested situation in the serving system.

\noindent\textbf{Systems compared.} \sysFCFS\ is stock vLLM~V1 scheduling.
\sysMLFQ\ is the Autellix multi-level feedback queue, which ranks a call by the
cumulative service and wait time of its agent run. \sysIMS\ is the system of this paper, with the learned
residual actuating priority and quantum; unless stated, \iMS\ client-side python decorator declare pattern type to the server-side it is annotating.
Label-free \iMS\ is the same system but with the type predicted from the agent's structure by the
type head at the server-side only (\S\ref{sec:labelfree}). 

\noindent\textbf{Metric.} Our primary metric is the mean end-to-end latency of an agent run, from
the submission of its first call to the completion of its last, in seconds, over all runs
(ALL). We average latencies and then compare the averages, a ratio of means, so that every second of
latency counts equally. Averaging each run's \emph{relative} change instead would give a
$10$\,s LATS run the same weight as a $1{,}000$\,s Chat conversation and would overstate the gain, most of all for LATS,
so we do not use it for headline numbers. We use relative change, however, to show how the \emph{Head-of-line (HoL) blocking} is being resolved.

\subsection{Headline Results}
\label{sec:headline}

\begin{table}[t]
\caption{Mean end-to-end latency (s) over 299 agent runs (N-300), Qwen3-4B on
four GPUs. Lower is better; ALL is the mean over all agent runs.}
\label{tab:main}
\centering\small

\begin{tabular}{lrrrr}
\toprule
System & Chat & LATS & ReAct & ALL \\
\midrule
\sysFCFS         & 224.1 & 69.8 & 182.7 & 158.7 \\
\sysMLFQ         & 277.1 & 39.3 & 149.4 & 154.9 \\
\sysIMS          & 285.0 & 13.1 & 107.4 & \textbf{134.6} \\
\sysIMS, label-free & 285.3 & 13.1 & 117.4 & 138.1 \\
\bottomrule
\end{tabular}

\end{table}

Table~\ref{tab:main} gives the headline. In the (N-300) congested situation, \iMS\ lowers the mean latency of an agent run to 134.6\,s, which is
13.1\% below \sysMLFQ\ (154.9\,s) and 15.2\% below \sysFCFS\ (158.7\,s). Neither baseline is best at everything: \sysFCFS\ is
best for long and worst for short, which is the \emph{Head-of-line (HoL) blocking}, \sysMLFQ\ the reverse for LATS, and \iMS\ is lowest on ALL because it is
best on the two types that carry most of the contention.

\begin{figure*}[t]
\centering
\includegraphics[width=\textwidth]{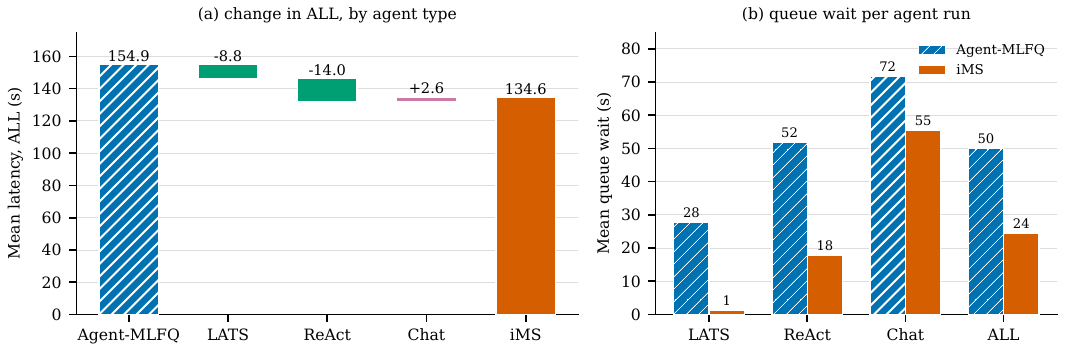}
\caption{Where the gain over \sysMLFQ\ comes from (N-300, Qwen3-4B, four GPUs). (a) The change in mean latency over all
agent runs, split by type (each type's change weighted by its share of the 299 runs). (b) Mean queue wait per agent run
(\sysFCFS\ does not log queue wait).}
\label{fig:gain}
\end{figure*}

\noindent\textbf{Where the gain comes from.} Two types account for all of it, and for a reason.
LATS agents are short, and \iMS\ recognizes that at their first call and places them at the top of the ladder, so their
latency falls from 39.3 to 13.1\,s and their queue wait from 27.6 to 1.2\,s. ReAct agents have an increasing hazard:
the longer a ReAct run has been going, the less remains (Figure~\ref{fig:hazard}), so \iMS\ lets the runs that are nearly done finish
first, taking ReAct from 149.4 to 107.4\,s. \sysMLFQ, which ranks by attained service, orders ReAct the wrong way round.
Figure~\ref{fig:gain} breaks the 20.3\,s gain over \sysMLFQ\ into its parts: LATS contributes $-8.8$\,s, ReAct $-14.0$\,s, and Chat
$+2.6$\,s, and queue wait is halved overall (50.1 to 24.3\,s).

\begin{figure}[t]
\centering
\includegraphics[width=\columnwidth]{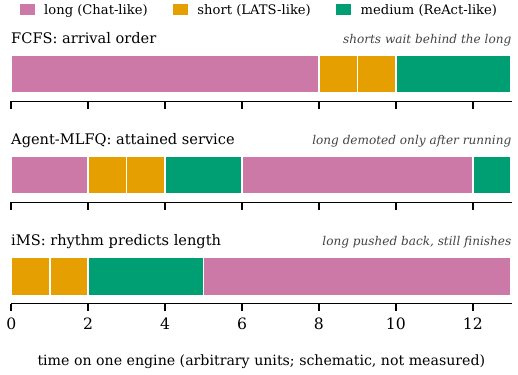}
\caption{Schematic of head-of-line blocking on one engine (toy durations, not measured). A long Chat-like call, two short LATS-like
calls and a medium ReAct-like call are served in the order each system would choose. Pushing the long call back lets the short ones finish
early at a small cost to the long one.}
\label{fig:hol}
\end{figure}

The gain also has a simple intuition, shown in Figure~\ref{fig:hol}. A long call that arrives first holds the engine while short
calls wait behind it (head-of-line blocking). \sysMLFQ\ only discovers that a call is long after it has run; \iMS\ reads the agent's
rhythm at its first call and puts the long agent behind the short ones from the start.

\noindent\textbf{Token latency.} Autellix also reports a token-latency metric: the end-to-end latency of an agent run divided by the
number of tokens it generated (ms per token), over Chat and ReAct. On it \sysIMS\ is level with \sysMLFQ\ (161.5 against 154.2\,ms),
and both are better than \sysFCFS\ (194.4\,ms). By type, ReAct's token latency improves (160 against 217\,ms under \sysMLFQ) and
Chat's rises (163 against 90.5\,ms), which is the same trade-off the next subsection examines.

\subsection{Steering Under a Wrong Prior}
\label{sec:d2}

\iMS\ has two parts that act at different moments. The \emph{prior} acts at discovery: the remaining-time table, learned offline from logged runs in the same way the graph encoder is pretrained, places an agent on the ladder at its first call. The \emph{steering}
acts afterwards. The learned residual sees the live rhythm through the graph encoder, next to the rhythm the prior believed, and uses it to shift the agent by at most one level, to order it within its level and to scale its quantum, toward the objective it was trained on:
avoiding head-of-line blocking, that is, low wait relative to service for the agent and for the agents it delays.
The cleanest test of steering is therefore a wrong prior. We break the table on purpose: D2 scales its remaining times by three, which moves ReAct
down exactly one ladder level (86\% of ReAct arrivals at level~1 on the correct table, 78\% at level~2 under D2).

\begin{table}[t]
\caption{N-300 with a table scaled $\times3$ (D2), mean end-to-end latency (s).}
\label{tab:d2}
\centering\small
\begin{tabular}{lrrrr}
\toprule
System & Chat & LATS & ReAct & ALL \\
\midrule
\sysFCFS & 224.1 & 69.8 & 182.7 & 158.7 \\
\sysMLFQ & 277.1 & 39.3 & 149.4 & 154.9 \\
\sysIMS, D2 & 258.1 & 11.4 & 174.7 & 148.3 \\
\bottomrule
\end{tabular}
\end{table}

\noindent\textbf{The objective is still met.} With the wrong table \iMS\ still beats both baselines on ALL (148.3\,s, 6.6\% below
\sysFCFS\ and 4.3\% below \sysMLFQ), and its Chat latency is 6.9\% \emph{below} \sysMLFQ's. The prior alone, with the residual switched off, already beats both baselines (6\% below \sysFCFS, 3\% below \sysMLFQ), so
the ladder carries most of this; what the steering adds is measured against that prior-only reference.

\noindent\textbf{The steering is visible.} Against the prior-only run under the same wrong table, three replicates of \iMS\ are 4.2--5.5\% faster on ALL (paired by agent run, against a clean reference run;
one of the three intervals excludes zero and the other two reach it), with the largest effect on Chat. The run-to-run spread of the prior-only arm itself is $-1.7\%$ (CI $[-4.9,+1.6]$). In the paired comparison with a second prior-only run, steering cuts queue wait on ALL by 12.1\% (CI $[-21.8,-1.1]$) and on Chat by 19.5\% (CI $[-31.2,-6.3]$), and it acts after arrival: it re-levels Chat 317 times against 25 for the prior-only run, and demotes at preemption 241 times against 2.
The steering moves the delay to where the prior misplaced it, which is what the objective asks for.

\noindent\textbf{It does no harm when the prior is right.} On the correct table the steering is neutral ($+2.0\%$ on ALL, CI $[-0.8,+5.3]$): the prior already meets the objective and there is nothing to correct.
The one-level bound is why steering cannot undo the move the wrong table made for ReAct; it is also why a learned component cannot drive the schedule far from its prior.
The margin over \sysMLFQ\ under D2 shrinks from 13\% to 4\% for that reason.

\subsection{No Starvation, and What Happens to Chat}
\label{sec:starve}

Head-of-line blocking is caused mainly by long calls in front of short ones, and both \sysMLFQ\ and \iMS\ attack it by pushing the long work back.
In our workload the long type is Chat. A scheduler that helps LATS and ReAct is therefore expected to delay Chat, and the question is whether it
delays Chat or \emph{starves} it. \iMS\ has no promotion sweep (\S\ref{sec:design}), so we check the tail of the latency distribution directly.

\noindent\textbf{No agent is starved.} Against \sysMLFQ\ on the same 299 agent runs, p99 end-to-end latency is unchanged
(617 against 618\,s) and so is the maximum (4{,}423 against 4{,}276\,s). Among the
matched agent runs, the ten longest under \sysMLFQ\ wait 43\% less under \iMS\
(106 $\to$ 60\,s) and finish in 1{,}066 instead of 1{,}094\,s. Mean queue wait falls for every type
(Figure~\ref{fig:gain}b), Chat included (71.6 $\to$ 55.4\,s). Anti-starvation therefore emerges dynamically from the residual and the ladder, which is consistent with a pushed-back Chat
agent still receiving decode steps between the short calls. This is an empirical result on these runs, not a worst-case guarantee. Queue wait is
recorded only for the two schedulers that log it, so \sysFCFS\ is excluded from the wait comparison.

\noindent\textbf{Chat is held back, not starved.} On matched Chat agent runs the paired mean difference against \sysMLFQ\ is
$+9.5$\,s (95\% bootstrap CI $[-5.9,+25.6]$\,s), which is statistically indistinguishable from zero, so Chat gives up almost nothing while the other two
types gain. The median is 4.6\% lower and p90 10.4\% lower under \iMS; p99 is unchanged ($+0.6$\%). The cost shows up
in the per token view, which divides by the tokens an agent run generates. Chat conversations that are held back have a high latency per token, so the
tail of Chat's per-token latency is longer (P99 956 against 235\,ms per token) even though the end-to-end tail, which is set by agent length, is the same for all systems (about 1{,}600\,s).
Chat is preempted more often (13.8 against 9.3 preemptions per instance) while the KV cache never exceeds 37\% utilization, so
these are the scheduler's priority preemptions and not memory evictions; each recomputes about 12 tokens, which is negligible
(0.001\,s). We read this as how  \iMS is holding the long agents back based on realtime trade-offs between not starving the longer agnet and allowing shorter agents to execute.

\subsection{How Much of the Oracle Gap Is Closed}
\label{sec:oraclegap}

\begin{figure*}[t]
\centering
\includegraphics[width=\textwidth]{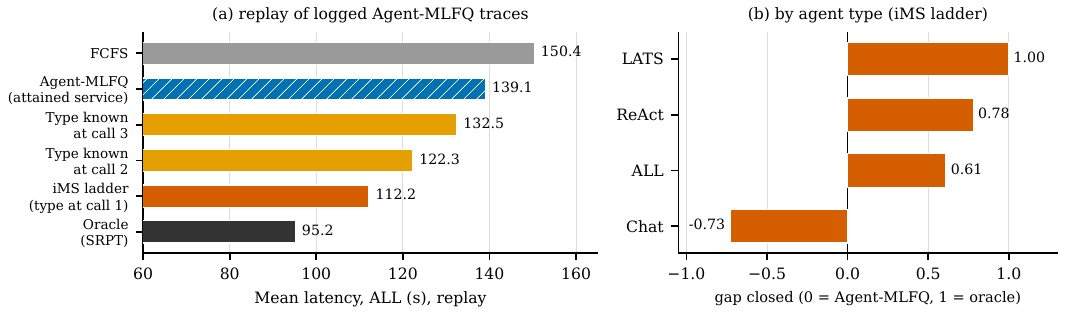}
\caption{Headroom to the oracle in replay (N-300 trace, out-of-fold table). (a) Mean latency over all runs by ordering; the second and third
type-known bars assume the type is learned only at call 2 or call 3, which is harsher than the type head, which types 61{,}640 of 62{,}000 ladder placements. (b) Share of the gap to the oracle closed, by type.}
\label{fig:oracle}
\end{figure*}

Beating two baselines does not say how much is left. To locate the headroom we replay logged \sysMLFQ\ traces offline on 16 slots per
engine with an out-of-fold remaining-time table, and compare the orderings with an
oracle, shortest remaining processing time~\citep{schrage1968srpt}, that knows
each agent's true remaining service (it is non-causal). The replay has no batching,
quanta, preemption cost or learned residual, and it overstates real gains by
about a factor of 1.5 ($-19.3\%$ in replay against $-13.1\%$ measured), so we use it for shares, not for headline numbers.
Table~\ref{tab:oracle} and Figure~\ref{fig:oracle} report the share of the gap from attained-service
ranking (the Autellix rule) to the oracle that each ordering closes.

\begin{table}[t]
\caption{Replay on the N-300 trace: mean end-to-end latency (s) by ordering, and
the share of the \sysMLFQ-to-oracle gap each ordering closes (1 = oracle, 0 = \sysMLFQ;
ALL, 95\% bootstrap CI over agent runs). ``\sysIMS\ (declared)'' knows the type at the first call; the next two learn it only at the second or third call.}
\label{tab:oracle}
\centering\footnotesize
\resizebox{\columnwidth}{!}{
\begin{tabular}{lrrrrrr}
\toprule
 & \sysFCFS & \sysMLFQ & \sysIMS\ & \sysIMS\ & \sysIMS\ & Oracle \\
 & & & call 1 & call 2 & call 3 & \\
\midrule
Chat  & 225.6 & 242.8 & 255.8 & 252.0 & 249.3 & 224.9 \\
LATS  & 43.9 & 41.6 & 21.9 & 35.8 & 39.5 & 21.9 \\
ReAct & 183.9 & 135.0 & 60.9 & 80.9 & 110.4 & 40.4 \\
ALL   & 150.4 & 139.1 & 112.2 & 122.3 & 132.5 & 95.2 \\
\midrule
Gap closed (ALL) & $-0.26$ & 0 & 0.61 & 0.38 & 0.15 & 1 \\
95\% CI & & & [0.48, 0.73] & [0.27, 0.48] & [0.07, 0.23] & \\
\bottomrule
\end{tabular}}
\end{table}

A ladder that knows the type at the first call closes 61\% of the gap (the oracle is $-31.5\%$ against \sysMLFQ, the ladder $-19.3\%$). By type it closes all of the
gap for LATS and 0.78 of it for ReAct. The remainder sits in Chat. This is where \iMS's choice shows: the oracle improves Chat by 7\% over \sysMLFQ, while the
typed ladder, which treats Chat as the long type and pushes it back, makes it slightly worse in replay (the share is $-0.73$). That is the trade-off the policy
manages: Chat is the long class whose delay buys the short agents' finish, and no signal we have predicts the remaining time of an individual Chat conversation,
so there is nothing to tell a short Chat run from a long one. The gap that is left is therefore informational, not a failure of the ordering rule,
since the oracle is the optimal mean-latency order given perfect information (for a single queue; batching and multiple engines are not modelled).
Both \sysMLFQ\ and \iMS\ address head-of-line blocking; \iMS\ does so with less cost to Chat than the ladder alone suggests, because the residual and the
absence of starvation keep Chat close to a tie in real serving (\S\ref{sec:starve}).

The call-2 and call-3 columns are not a label-free result. They assume the
type is learned only after the second or third call, which is much harsher than the type head; real label-free
serving is in \S\ref{sec:eval-lf}. The gain decays by about seven points per call of delay, which is why the type has to be read at the first call.

The remaining-time table in this replay is scored out of fold. Splitting by arrival order instead
(fit on the earlier half of the agents, score the later half, and the reverse)
leaves the result intact: the typed ladder closes 0.72 [0.60, 0.82] of the
gap, against 0.61 for the random split, so the table is not merely recalling the
agents it was fit on.

\subsection{Serving Label-Free}
\label{sec:eval-lf}

The results so far tell \iMS\ each agent's type. Table~\ref{tab:labelfree} and \S\ref{sec:labelfree} remove that: the type head predicts it from the structure of the
agent's call graph. Label-free \iMS\ is within 0.4--2.6\% of the declared-type system on ALL and 10.8--11.6\% below
\sysMLFQ, so the gain does not depend on being told the type.

\subsection{Transfer to a Second Model}
\label{sec:model}

Finally, we ask whether the policy depends on the model it was trained on. We evaluate the policy trained on Qwen3-4B, unchanged and without retraining, on
Qwen3-30B-A3B-Instruct-2507-FP8 (same 299 agent runs, four GPUs). The 30B is a mixture-of-experts model; with FP8 weights its
experts cannot be split across four data-parallel engines, so we serve it with
expert parallelism, which couples the four engines in lockstep. This is a different serving regime
from the 4B runs: latencies by default are about twice as high (\sysFCFS\ ALL 338.4\,s against 158.7\,s), so numbers should not be compared across models in absolute terms.
We ran \sysMLFQ\ twice under the same configuration. The runs differ by 3.8\% on ALL (317.6 and 305.4\,s; the second on an idle host), which is the only
estimate we have of run-to-run noise, and we take the idle-host run as the baseline.

\begin{table}[t]
\centering
\caption{Mean end-to-end agent-run latency (s), Qwen3-30B-A3B-FP8, 299 agent runs, expert-parallel serving. Single runs. The two \sysMLFQ\ rows are replicates; $\Delta$ is against the idle-host replicate (305.4\,s).}
\label{tab:model}
\small
\resizebox{\columnwidth}{!}{
\begin{tabular}{lrrrrr}
\toprule
System & Chat & LATS & ReAct & ALL & $\Delta$ \\
\midrule
\sysFCFS & 479.0 & 143.3 & 394.3 & 338.4 & \\
\sysMLFQ\ (idle host) & 532.2 & 71.5 & 311.1 & 305.4 & \\
\sysMLFQ\ (replicate) & 558.1 & 77.8 & 319.1 & 317.6 & $+4.0\%$ \\
\sysIMS\ (4B table) & 608.5 & 17.0 & 249.7 & 291.5 & $-4.6\%$ \\
\sysIMS\ (30B table, ladder $\times3$) & 573.0 & 16.6 & 318.7 & 302.7 & $-0.9\%$ \\
\sysIMS\ (retrained on 30B) & 563.2 & 32.5 & 319.1 & 304.9 & $-0.2\%$ \\
\bottomrule
\end{tabular}}
\end{table}

Table~\ref{tab:model} shows that the part of the gain that comes from the ladder's treatment of short agents transfers, and the rest does not.
LATS falls from 71.5\,s to between 16.6 and 32.5\,s in every \iMS\ arm, and mean queue wait falls sharply (from 95.3 to 37.5\,s in the retrained arm, and from 97.0 to 40.0\,s with the 4B table),
without starving the longest agents (the ten longest-waiting wait 44\% less with the 4B table and 56\% less with the rescaled ladder). The gain on ALL is smaller: it is largest with the unchanged 4B table (8.2\% below the replicate and 4.6\% below the idle-host \sysMLFQ, 13.9\% below \sysFCFS)
and within the 3.8\% run-to-run spread for the other two arms. Two things limit it. First, ReAct does not improve with a table fitted to the 30B (318.7 and 319.1 against 311.1\,s)
although its queue wait falls from 123 to 26\,s in the retrained arm: ReAct's time outside the queue grows, which we cannot explain from these measurements and have not yet isolated.
Second, Chat is pushed back further here (with the 4B table, preemptions per instance double from 15.6 to 30.0, with KV utilization never above 9\%), which fits the trade-off of the previous sections:
the paired Chat difference against the replicate is $+50.4$\,s with the 4B table, and not distinguishable from zero with the rescaled ladder ($+14.9$\,s, CI $[-2.7,+32.9]$).
We read this as partial model dependence: the type-aware ladder carries over, the learned part is tuned to the model it was trained on, and
retraining on the 30B at the full recipe is planned.
\section{Discussion and Limitations}
\label{sec:disc}

The evaluation shows that reading an agent's rhythm and scheduling by it beats both baselines on the mixed load we study. This section is about
how far that conclusion reaches. We say what the learned policy contributes, where the design makes a deliberate trade, what did not
work, and where the evidence stops.

\noindent\textbf{What each half contributes.} \iMS\ is a prior plus steering. The prior, the remaining-time table keyed by the rhythm the graph encoder reads, places each agent at discovery and carries most of the win over
\sysMLFQ: in replay a typed ladder alone gains 19\% over attained-service ranking, and the real system realizes 13\%. The steering is a bounded learned residual that sees the live rhythm next to the rhythm the prior believed,
and it keeps the system on its objective of avoiding head-of-line blocking when the prior is wrong: under a table scaled by three it still beats both baselines and adds a further 4--5\% over the prior alone (\S\ref{sec:d2}),
and on a correct table it leaves a good schedule alone. That is the division of labour we designed: a prior learned offline from logs, a steering learned online against the objective, and a one-level bound between them.

\noindent\textbf{How Chat is held back, and how it is relieved.} Head-of-line blocking is caused by long calls ahead of short ones, so a scheduler that helps the short agents delays the long one, and in this workload the long agent is Chat.
The table assigns every Chat agent a predicted remaining time of at least 66\,s even at zero attained service, so no Chat agent arrives at $L_0$ under \iMS\ (10\% do under \sysMLFQ).
That placement is the design, but it is not the only thing that decides a Chat agent's turn. The learned $\pi$ gives two further levers. First, it can shift an agent one level either way, promoting or demoting it.
Second, $\pi$ orders the requests \emph{within} a level, through the priority heap that serves the highest $\pi$ first, and scales the quantum: within a level a short Chat agent can be served ahead of a long one, and a long one held back,
without either leaving the level. Both levers act from the third call of an agent, when the steering starts; before that the ladder places an agent alone, so the shortest Chat agents, which finish in one or two calls, are
the ones for whom the prior's placement is all there is. The measured cost lands there: \iMS\ is 2.3$\times$ slower than \sysMLFQ\ on the shortest third of Chat agents and about 0.8--0.9$\times$ on the rest, and Chat as a whole is
statistically unchanged (\S\ref{sec:starve}).

\noindent\textbf{Priority and placement are separate halves.} \iMS's priority action is the scheduling half of the design. Lock and swap belong to the other half, the autoscaler, which decides where KV state lives; they are off in every result reported here, so the numbers measure the
priority action alone. We kept the halves apart on purpose. On these workloads the engines are balanced, prefill is cheap relative to decode and memory is rarely under pressure (KV utilization peaked at 41\% in one training run), so placement has little to gain, and the priority schedule
does not depend on it. The aim of the autoscaler is to move state without interrupting priority: it acts on where an agent's blocks live, and the ladder keeps ordering whatever runs. An anti-starvation term ($\beta=1.5$ and $3$) showed no gain
at 197 agent runs and is off by default, consistent with the tail results of \S\ref{sec:starve}.

\noindent\textbf{Limitations of the priority solution.}
\begin{itemize}
\item \emph{Scale of evidence.} One LLM model (Qwen3-4B) and one platform of four GPUs; a transfer test to Qwen3-30B-A3B-FP8 in a different serving regime was performed.
\item \emph{Scope of the workload.} Three rhythms, one pattern per agent run; cross-pattern propagation is planned.
\item \emph{The prior.} The remaining-time table is fit offline (online learning is planned), and the type head for lable-free would be extended.
\item \emph{Short Chat agents.} Steering starts at an agent's third call, and when the table predicts no usable remaining time for Chat, those shortest Chat agents are served by the ladder alone and are slower than under \sysMLFQ\ (\S\ref{sec:disc}, above).
\end{itemize}

\noindent\textbf{Takeaway.} The claim the evidence supports is specific: given a mixed load of three agent rhythms, reading the rhythm from the call graph and ordering by it ease \emph{Head-of-line (HoL) blocking} and beats attained-service ranking
by 13\% and stock scheduling by 15\%, without starving any type, and it keeps most of that gain without being told the type.

\section{Related Work}
\label{sec:related}

\iMS\ sits between three bodies of work: LLM serving engines and their schedulers, systems that
make serving aware of the application above it, and learned resource managers for microservices. We take them in that order, then
the work behind the planned autoscaler and the scheduling theory the ladder rests on.

\noindent\textbf{Serving engines and request-level scheduling.} vLLM introduced
PagedAttention for block-based KV management~\citep{vllm}; SGLang reuses KV state
across structured language-model calls~\citep{sglang}; vAttention keeps KV memory
virtually contiguous~\citep{vattention}. FastServe cuts head-of-line blocking
for individual requests with a skip-join multi-level feedback queue and
token-level preemption~\citep{fastserve}, while DistServe disaggregates prefill
from decoding~\citep{distserve}. TRAIL schedules with embedding-based predictions
of output length~\citep{trail}. These optimize requests or batches. \iMS\ shares
the feedback-queue mechanism but drives it with a learned policy over the
structure of the agent; KV placement is the subject of the planned extension.

\noindent\textbf{Application- and agent-aware serving.} Parrot exposes the
dependencies between an application's requests through semantic variables, so the
service can optimize end-to-end latency~\citep{parrot}. Autellix schedules whole
agent runs by their cumulative service and wait time~\citep{autellix}. Parrot takes
the dependencies from annotations by the application, and Autellix ranks a run by what it has consumed so far, without
knowing what kind of agent it is. \iMS\ instead learns a
representation of the running call graph and engine telemetry and conditions the ladder on the
pattern's rhythm, which is what lets it order a nearly-finished ReAct run ahead of a fresh one, the opposite of attained-service ranking.

\noindent\textbf{Learned resource management for microservices.} FIRM localizes
SLO-violating microservice instances with an SVM and reprovisions their
resources with a DDPG agent trained under injected contention~\citep{firm};
Seer predicts QoS violations with deep learning~\citep{seer}, and Sieve uses
Granger causality over monitored metrics to find their causes~\citep{sieve}.
\iMS\ borrows the two-level structure and the idea of generating contention on
demand, but acts on request priority (and, planned, KV placement) rather than
container resources, and the unit it reasons about is a stochastic,
prompt-invoked pattern rather than a fixed RPC graph.

\noindent\textbf{Elasticity and tiering.} Elastic scale-out of stateful
partitioned systems~\citep{minhas2012elastic} and SLO-driven far-memory
tiering with learned autotuning~\citep{SDfarMemory2019} motivate the planned
autoscaler; warehouse-scale studies show how allocator
behaviour varies with workload~\citep{weiner2024characterizing}.

\noindent\textbf{Machine learning for systems.} The MLSys community has argued for
learned components inside systems code and for metrics beyond accuracy, such as
latency and memory~\citep{ratner2019mlsys}.

\noindent\textbf{Scheduling theory.} Shortest remaining processing time is
optimal for mean latency when remaining service is known~\citep{schrage1968srpt};
non-clairvoyant schedulers approximate it from attained service, and the
remaining-time table of \iMS\ replaces that proxy with a per-pattern estimate.

\noindent\textbf{Positioning.} In short, request-level schedulers see calls, application-aware systems see declared structure or accumulated service, and learned
resource managers act on containers. \iMS\ acts on request priority, reads the rhythm of the agent from the running graph, and keeps learning off the serving path.

\section{Conclusion}
\label{sec:conclusion}

Agentic serving asks an engine to schedule chains of dependent calls, not
independent requests. We presented \iMS, which treats the design patterns inside
an agent as Intelligent Microservices, learns which computation rhythm each one
follows, and acts on it through a bounded residual over a hazard ladder, with all
learning kept off the token-generation path. On Qwen3-4B with four GPUs the
priority action lowers mean agent latency by 13\% against Agent-MLFQ and 15\%
against FCFS, serves almost as well without declared types, and leaves Chat
statistically unchanged, with no starvation. The gain comes mostly from reading each agent's rhythm and ordering by it, which closes
61\% of the replay gap to an oracle that knows every agent's remaining time; the learned part is worth
most where the prior is wrong, and the gap that remains is concentrated in Chat, where no signal we have
predicts remaining time. The gain carries to a larger model in part (the short-agent and queue-wait effects transfer; the margin on ALL is within run-to-run spread), and we
state its limits in \S\ref{sec:disc}. The elastic layer, which decides where KV state lives and
when capacity changes, is the next step.

\bibliographystyle{ACM-Reference-Format}\bibliography{../shared/refs}
\end{document}